\documentclass[12pt,draftcls,journal,onecolumn]{IEEEtran}
\usepackage{pslatex}
\usepackage{amsmath,amssymb,amsthm}
\usepackage{xcolor}
\DeclareMathOperator{\Tr}{Tr}
\newtheorem{theorem}{Theorem}
\newtheorem{lemma}[theorem]{Lemma}
\newtheorem{remark}[theorem]{Remark}
\newtheorem{example}[theorem]{Example}

\begin{document}
\title{Weight Distributions and Generalized Hamming Weights of Two Families of Linear Codes}
\author{Xiaoqiang Wang, Rongtao Zhao, Jiawei He$^{*}$, Dabin Zheng}

\renewcommand{\thefootnote}{\empty}
\footnotetext{\thanks{Corresponding author*. }
\newline \indent ~Xiaoqiang Wang, Rongtao Zhao and Dabin Zheng are with the Hubei Key Laboratory of Applied Mathematics, Faculty of Mathematics and Statistics, Hubei University, Wuhan 430062, China (E-mail: waxiqq@163.com; zhaorongta@163.com; dzheng@hubu.edu.cn).
\newline \indent ~Jiawei He is with the School of Mathematics and Information Science, Nanchang Hangkong University, Nanchang 330036, China (E-mail: hjwywh@mails.ccnu.edu.cn).
}

\maketitle
\begin{abstract}
Determining weight distributions and generalized Hamming weights is important for understanding the error-correcting properties of linear codes and their applications to information-theoretic security. Let $q=p^e$, where $p$ is an odd prime and $e$ is a positive integer, and let $\Tr$ denote the absolute trace from $\mathbb F_q$ to $\mathbb F_p$.
We construct two families of $p$-ary linear codes by evaluating $\Tr(ax+by)$, with $a,b\in\mathbb F_q$, on the defining sets
\[
D_i=\left\{
(x,y)\in\mathbb F_q^2\setminus\{(0,0)\}:
\Tr\bigl(f_i(x,y)\bigr)=0
\right\},
\qquad i=1,2,
\]
where $f_1(x,y)=x^2+x^5y$ and $f_2(x,y)=x+x^2y$.
By counting solutions of trace equations, we determine the weight distribution of the first family when $\gcd(5,(q-1)/(p-1))=1$ and of the second family for every $e$.
By maximizing $|D_i\cap W|$ over $\mathbb F_p$-subspaces $W$ of prescribed dimensions, we obtain all generalized Hamming weights of the first family under the same coprimality condition and of the second family for odd $e$.
To the best of our knowledge, the weight distributions obtained here are new except in a few special cases.
We also prove that each code is minimal if and only if $e\geq2$, with the coprimality condition imposed only on the first family.
In particular, when $e=2$, the second family yields minimal codes that violate the Ashikhmin Barg condition for every odd prime $p$.
\end{abstract}


\section{Introduction}\label{sec:introduction}

Let $p$ be a prime. An $[n,k,d]$ linear code $\mathcal{C}$ over $\mathbb F_p$ is a $k$-dimensional subspace of $\mathbb F_p^n$ with minimum Hamming distance $d$. If $A_i$ denotes the number of codewords of Hamming weight $i$, then $(A_0,A_1,\ldots,A_n)$ is the weight distribution of $\mathcal{C}$, and $W_\mathcal{C}(z)=\sum_{i=0}^n A_iz^i$ is its Hamming weight enumerator. A code is called a $t$-weight code if exactly $t$ distinct nonzero weights occur. Weight distributions provide information beyond the minimum distance and are fundamental to the study of linear codes~\cite{HuffmanPless2003}. Few weight codes also have connections with strongly regular graphs and secret sharing schemes~\cite{CalderbankKantor1986,CarletDingYuan2005}.

A useful approach to constructing such codes is to evaluate trace functions on a suitably chosen defining set. If $q=p^e$ and $D=\{d_1,\ldots,d_n\}\subseteq\mathbb F_q$, one considers
\[
\mathcal{C}_D=\{(\Tr(ad_1),\ldots,\Tr(ad_n)):a\in\mathbb F_q\},
\]
where $\Tr$ is the absolute trace from $\mathbb F_q$ to $\mathbb F_p$~\cite{LidlNiederreiter1997}.
The set $D$ is called the \emph{defining set} of $\mathcal{C}_D$. The choice of $D$ allows weights to be computed using character sums or the value distribution of a defining function. Constructions using cyclotomy, Boolean functions, and defining sets are discussed in~\cite{DingNiederreiter2007,Ding2016,Xiang2016}. Further few weight constructions and their weight distributions can be found in~\cite{DingDing2015,TangEtAl2016,Mesnager2017}; see~\cite{LiMesnager2020} for a survey of constructions from cryptographic functions.

For an $r$-dimensional subcode $U$ of $\mathcal{C}$, let $\operatorname{Supp}(U)$ be the union of the supports of its codewords. The $r$-th generalized Hamming weight is
\[
d_r(\mathcal{C})=\min\{|\operatorname{Supp}(U)|:U\leq \mathcal{C},\ \dim_{\mathbb F_p}U=r\},
\qquad 1\leq r\leq k.
\]
The sequence $(d_1(\mathcal{C}),\ldots,d_k(\mathcal{C}))$ is the weight hierarchy, with $d_1(\mathcal{C})=d$. Wei~\cite{Wei1991} established its basic properties and duality. Generalized Hamming weights have applications to the wire-tap channel of type~II and trellis complexity~\cite{OzarowWyner1984,Forney1994}.
Geometric methods provide a useful approach to higher weights~\cite{TsfasmanVladut1995}. Results for Reed Muller codes, irreducible cyclic codes, and defining-set codes can be found in~\cite{HeijnenPellikaan1998,YangEtAl2015,JianFengWu2017,Li2021}. Related studies of weight distributions and weight hierarchies appear in~\cite{LiLi2021,LiLi2022,LiChenQu2022,HuLiLi2025,LiLi2025,QiaoDu2025}. A common approach for defining set codes is to maximize intersections of the defining set with subspaces of prescribed dimensions.

Minimality concerns another aspect of codeword supports. A nonzero codeword $\mathbf c\in \mathcal{C}$ is minimal if every nonzero $\mathbf u\in \mathcal{C}$ satisfying $\operatorname{Supp}(\mathbf u)\subseteq\operatorname{Supp}(\mathbf c)$ is a scalar multiple of $\mathbf c$. A linear code is minimal if all its nonzero codewords are minimal. Massey~\cite{Massey1993} related minimal codewords of the dual code to the access structure of a linear secret sharing scheme. Ashikhmin and Barg~\cite{AshikhminBarg1998} gave the useful sufficient condition
$
\frac{w_{\min}}{w_{\max}}>\frac{p-1}{p},
$
where $w_{\min}$ and $w_{\max}$ are the minimum and maximum nonzero weights. Further constructions and applications to secret sharing are studied in~\cite{YuanDing2006}. This condition is not necessary; examples violating it are given in~\cite{DingHengZhou2018,HengDingZhou2018,BartoliBonini2019}. Geometric constructions and characterizations via cutting blocking sets appear in~\cite{BoniniBorello2021,AlfaranoBorelloNeri2022,TangEtAl2021}. In particular, the hyperplane spanning characterization in~\cite{AlfaranoBorelloNeri2022,TangEtAl2021} will be used to establish minimality for our codes.

Quadratic forms~\cite{LiLi2022} and exponential sums~\cite{DingDing2015,TangEtAl2016}
are standard tools for determining the weight distributions of linear codes
defined by trace equations. To construct minimal linear codes with few
nonzero weights, we propose a new method for selecting defining sets.
This method does not require the defining functions to be quadratic forms.
We determine the weight distribution of the first family by direct
counting and that of the second by combining exponential sums with
counting over $\mathbb F_p$. Our two constructions are as follows.

Let $p$ be an odd prime and $q=p^e$, where $e$ is a positive integer.
Put $f_1(x,y)=x^2+x^5y$ and $f_2(x,y)=x+x^2y$.
For $i\in\{1,2\}$, we consider the linear code
\[
\mathcal{C}_{D_i}
=\bigl\{(\Tr(ax+by))_{(x,y)\in D_i}:
a,b\in\mathbb F_q\bigr\},
\]
where
$
D_i=\bigl\{(x,y)\in\mathbb F_q^2\setminus\{(0,0)\}:
\Tr(f_i(x,y))=0\bigr\}.
$
Our main results are as follows.

\begin{enumerate}
\item For the first family, we determine the weight distribution and the complete weight hierarchy in Theorems~\ref{thm:fifth-enumerators} and~\ref{thm:fifth-ghw} under
\[
\gcd\left(5,\frac{p^e-1}{p-1}\right)=1.
\]

\item For the second family, Theorems~\ref{thm:5} and~\ref{thm:second-even} give the weight distributions for odd and even $e$, respectively. For odd $e$, Theorem~\ref{thm:6} gives the complete weight hierarchy.

\item Theorems~\ref{thm:first-minimal} and~\ref{thm:second-minimal} show that $\mathcal{C}_{D_1}$ and $\mathcal{C}_{D_2}$ are each minimal if and only if $e\geq2$, with the above coprimality condition imposed only on $\mathcal{C}_{D_1}$.
In particular, when $e=2$, $\mathcal{C}_{D_2}$ is minimal for every odd prime $p$ even though it does not satisfy the Ashikhmin Barg 
weight ratio condition (Remark~\ref{rem:minimal-outside-ab}).
\end{enumerate}

The rest of this paper is organized as follows. Section~\ref{sec:preliminaries} fixes the notation and recalls the standard tools. In Section~\ref{sec:main-results}, we study the weight distribution, generalized Hamming weights, and minimality of the corresponding code. Section~\ref{sec:conclusion} concludes the paper.

\section{Preliminaries}\label{sec:preliminaries}

In this section, we recall the character sum identities and the standard criteria used to calculate generalized Hamming weights and establish minimality. The calculations for the two defining sets are given in the corresponding subsections of Section~\ref{sec:main-results}.

\subsection{Character Sums}\label{sec:notation}\label{sec:characters}

Let $p$ be an odd prime, $e$ be a positive integer, and $q=p^e$. All vector space dimensions and spans are over $\mathbb F_p$ unless stated otherwise. We write $\mathbb F_q^*=\mathbb F_q\setminus\{0\}$ and denote the absolute trace by $\Tr(x)=x+x^p+\cdots+x^{p^{e-1}}$.
Let $\zeta_p=\exp(2\pi\sqrt{-1}/p)$ and $\chi(x)=\zeta_p^{\Tr(x)}$. Thus $\chi$ is the canonical additive character of $\mathbb F_q$. Character orthogonality~\cite[Ch.~5]{LidlNiederreiter1997} gives
\begin{equation*}
\sum_{x\in\mathbb F_q}\chi(ax)=
\begin{cases}q,&a=0,\\0,&a\neq0,\end{cases}
\qquad
\frac1p\sum_{z\in\mathbb F_p}\zeta_p^{zt}=
\begin{cases}1,&t=0,\\0,&t\neq0,\end{cases}
\end{equation*}
for $a\in\mathbb F_q$ and $t\in\mathbb F_p$. In particular, for
$d\in\mathbb F_q^*$ and $s\in\mathbb F_p$, we have
\begin{equation}\label{eq:single-trace-count}
\#\{y\in\mathbb F_q:\Tr(dy)=s\}
=p^{e-1}.
\end{equation}

For quadratic exponents, let $\eta_q$ and $\eta_p$ be the quadratic characters of $\mathbb F_q$ and $\mathbb F_p$. Let $G=\sum_{x\in\mathbb F_q^*}\eta_q(x)\chi(x)$. The quadratic exponential sum formula~\cite[Theorem~5.33]{LidlNiederreiter1997} is
\[
\sum_{x\in\mathbb F_q}\chi(ax^2+bx)
=\eta_q(a)G\chi\!\left(-\frac{b^2}{4a}\right),
\qquad a\in\mathbb F_q^*,\ b\in\mathbb F_q.
\]
The evaluation of the quadratic Gauss sum in~\cite[Theorem~5.15]{LidlNiederreiter1997} gives
\[
G=(-1)^{e-1}\varepsilon_p^{\,e}\sqrt q,
\]
where $\varepsilon_p=1$ for $p\equiv1\pmod4$ and $\varepsilon_p=\sqrt{-1}$ for $p\equiv3\pmod4$. In particular, $G^2=\eta_q(-1)q$.
The following result is given in \cite{DingDing2015}.
\begin{lemma}[{\cite[Lemma~9]{DingDing2015}}]\label{lem:quadratic-trace-zero-count}
Let $p$ be an odd prime, $q=p^e$ with $e\geq1$, and $\eta_p$ be the quadratic character of $\mathbb F_p$. If
\[
T=\bigl|\{x\in\mathbb F_q:\Tr(x^2)=0\}\bigr|,
\]
then
\begin{equation}\label{eq:fifth-square-count}
T=\begin{cases}
p^{e-1},&e\text{ odd},\\
p^{e-1}-(p-1)\eta_p(-1)^{e/2}p^{e/2-1},&e\text{ even}.
\end{cases}
\end{equation}
\end{lemma}

By~\cite[Lemma~7]{DingDing2015}, for every $z\in\mathbb F_p^*$ we have
\begin{equation}\label{eq:quadratic-character-restriction}
\eta_q(z)=\eta_p(z)^e=
\begin{cases}
\eta_p(z),&e\text{ odd},\\
1,&e\text{ even}.
\end{cases}
\end{equation}

\subsection{Generalized Hamming Weights and Minimal Codes}\label{sec:ghw}

Let $V=\mathbb F_q^2$, viewed as a $2e$-dimensional vector space over $\mathbb F_p$.
For $D\subseteq V\setminus\{(0,0)\}$, define
\[
\mathbf c(a,b)=(\Tr(ax+by))_{(x,y)\in D},
\qquad
\mathcal{C}_D=\{\mathbf c(a,b):a,b\in\mathbb F_q\}.
\]
Each coordinate is indexed by a point of $D$, so the code has length $n=|D|$. Since $a,b\in\mathbb F_q$, $\mathcal{C}_D$ is an $\mathbb F_p$-linear code of dimension at most $2e$. Its dimension is $2e$ exactly when $\mathbf c(a,b)=\mathbf0$ forces $(a,b)=(0,0)$, that is, when distinct parameter pairs give distinct codewords.

To determine the generalized Hamming weights of $\mathcal{C}_{D_i}$, we maximize
$|D_i\cap W|$ over all subspaces $W\leq V$ of a prescribed dimension.
For fixed $x$, the trace equation defining $D_i$ is linear in $y$.
We use the following result to count the solutions $y$ for which $(x,y)\in W$.

\begin{lemma}\label{lem:rank-nullity}
Let $U$ and $U'$ be vector spaces over $\mathbb F_p$ with $\dim U<\infty$,
and let $L:U\to U'$ be linear.
Its kernel and image are
\[
\ker L=\{u\in U:L(u)=0\},\qquad
\operatorname{im}L=\{L(u):u\in U\}.
\]
Then
\[
\dim U=\dim(\ker L)+\dim(\operatorname{im}L),
\]
where $\dim(\ker L)$ is the nullity of $L$ and
$\dim(\operatorname{im}L)$ is its rank.
\end{lemma}

For a linear code $\mathcal{C}\leq\mathbb F_p^n$, write $\operatorname{Supp}(\mathbf c)=\{j:c_j\neq0\}$ and $\operatorname{wt}(\mathbf c)=|\operatorname{Supp}(\mathbf c)|$.  The support of a subcode $U$ is $\operatorname{Supp}(U)=\bigcup_{\mathbf c\in U}\operatorname{Supp}(\mathbf c)$, and its minimum size among $r$-dimensional subcodes is $d_r(\mathcal{C})$~\cite{Wei1991}. To calculate these generalized weights for $\mathcal{C}_D$, we use the following known intersection formula.

\begin{lemma}[{\cite[Proposition~1]{LiLi2021}}]\label{lem:3}
If $\dim \mathcal{C}_D=2e$, then
\begin{equation}\label{eq:1}
d_r(\mathcal{C}_D)=n-
\max_{\substack{W\leq V\\\dim W=2e-r}}|D\cap W|,
\qquad 1\leq r\leq2e.
\end{equation}
\end{lemma}

A linear code $\mathcal{C}$ over $\mathbb F_p$ is minimal if, for all $\mathbf u,\mathbf c\in \mathcal{C}\setminus\{\mathbf0\}$,
\[
\operatorname{Supp}(\mathbf u)\subseteq\operatorname{Supp}(\mathbf c)
\quad\Longrightarrow\quad
\mathbf u=\lambda\mathbf c
\quad\text{for some }\lambda\in\mathbb F_p^*.
\]
Ashikhmin and Barg~\cite{AshikhminBarg1998} gave the sufficient condition $w_{\min}/w_{\max}>(p-1)/p$, where $w_{\min}$ and $w_{\max}$ are the minimum and maximum nonzero weights. We next give a necessary and sufficient condition for a linear code to be minimal, which is given in \cite[Sec.~III]{TangEtAl2021}.

\begin{lemma}[{\cite[Proposition~3.3 and Theorem~3.4]{AlfaranoBorelloNeri2022}}]\label{lem:minimal-hyperplane}
Let $D\subseteq V\setminus\{(0,0)\}$ satisfy $\operatorname{span}_{\mathbb F_p}(D)=V$. Then $\mathcal{C}_D$ is minimal if and only if
\[
\dim_{\mathbb F_p}\operatorname{span}_{\mathbb F_p}
\bigl\{(x,y)\in D:\Tr(ax+by)=0\bigr\}=2e-1
\]
for every $(a,b)\in\mathbb F_q^2\setminus\{(0,0)\}$.
\end{lemma}

\section{Main Results}\label{sec:main-results}

In this section, we study the weight distributions, generalized
Hamming weights, and minimality of the two families of linear codes.
We present the results and proofs for each family in turn.

\subsection{The First Family of Linear Codes}\label{sec:first}

The first family of $p$-ary linear code is given by
\begin{equation}\label{eq:CD1}
\mathcal{C}_{D_1}=\bigl\{(\Tr(ax+by))_{(x,y)\in D_1}:
a,b\in\mathbb F_q\bigr\},
\end{equation}
where
$
D_1=\bigl\{(x,y)\in\mathbb F_q^2\setminus\{(0,0)\}:
\Tr(x^2+x^5y)=0\bigr\}.
$
Throughout this subsection, we assume that
\begin{equation}\label{eq:fifth-hypothesis}
\gcd\left(5,\frac{q-1}{p-1}\right)=1.
\end{equation}
For $a,b\in\mathbb F_q$, write
$\mathbf c_1(a,b)=(\Tr(ax+by))_{(x,y)\in D_1}$.
For $x\in\mathbb F_q^*$, write
$
[x]=x\mathbb F_p^*
   =\{\lambda x:\lambda\in\mathbb F_p^*\}.
$
It is the set of nonzero vectors in the one dimensional
$\mathbb F_p$-subspace generated by $x$, and represents a projective point.
Each such class contains exactly $p-1$ elements. By~\eqref{eq:fifth-hypothesis},
raising to the fifth power permutes the cyclic quotient
$\mathbb F_q^*/\mathbb F_p^*$ of order $(q-1)/(p-1)$. Thus
\begin{equation}\label{eq:fifth-class-permutation}
[x]\longmapsto[x^5]\quad\text{is a permutation of the projective points.}
\end{equation}

Let $A$ be any $\mathbb F_p$-linear subspace of $\mathbb F_q$, and put
$d=\dim_{\mathbb F_p}A$, where $0\leq d\leq e$.
For an $\mathbb F_p$-basis $a_1,\ldots,a_d$ of $A$, we have
\[
A=\operatorname{span}_{\mathbb F_p}\{a_1,\ldots,a_d\}
 =\left\{\sum_{i=1}^{d}\lambda_i a_i:
 \lambda_1,\ldots,\lambda_d\in\mathbb F_p\right\}.
\]
Here $\operatorname{span}_{\mathbb F_p}\{a_1,\ldots,a_d\}$ denotes
the $\mathbb F_p$-linear span of $a_1,\ldots,a_d$, that is,
the subspace consisting of all linear combinations of these elements
with coefficients in $\mathbb F_p$.
The basis elements $a_1,\ldots,a_d\in\mathbb F_q$ are linearly independent
over $\mathbb F_p$, so $|A|=p^d$.
When $d=0$, the empty sum is understood as $0$, and $A=\{0\}$.
The following lemma gives a useful consequence of~\eqref{eq:fifth-class-permutation} for every such subspace $A$.

\begin{lemma}\label{lem:fifth-power-preimage}
Let $\gcd\left(5,\frac{q-1}{p-1}\right)=1$. Then for every
$\mathbb F_p$-linear subspace $A$ of $\mathbb F_q$, we have
\[
    \left|\{x\in\mathbb F_q:x^5\in A\}\right|=|A|=p^d.
\]
\end{lemma}

\begin{proof}
If $A=\{0\}$, then $x^5\in A$ holds exactly when $x=0$,
and the result is immediate. Suppose that $A\neq\{0\}$.
Since $A$ is an $\mathbb F_p$-linear subspace, for every
$a\in A\setminus\{0\}$ we have
\[
[a]=\{\lambda a:\lambda\in\mathbb F_p^*\}\subseteq A.
\]
Consequently, $A\setminus\{0\}$ is a disjoint union of
$(|A|-1)/(p-1)$ projective points, each containing $p-1$ elements.
Fix one of these target projective points $[a]\subseteq A$.
By~\eqref{eq:fifth-class-permutation}, there is a unique
projective point $[b]$ satisfying
$
[b^5]=[a].
$

We first show that
$
[b]\subseteq\{x\in\mathbb F_q^*:x^5\in[a]\}.
$
Take any $x\in[b]$.
By the definition of $[b]$, we can write
$x=\lambda b$ for some $\lambda\in\mathbb F_p^*$.
Since $\lambda^5\in\mathbb F_p^*$, we obtain
\[
x^5=\lambda^5b^5
\in b^5\mathbb F_p^*
=[b^5]=[a].
\]
As $x\neq0$ and $x\in[b]$ was arbitrary,
this proves the desired inclusion.

Conversely, if $x\in\mathbb F_q^*$ satisfies $x^5\in[a]$, then
$[x^5]=[a]=[b^5]$. Since $\gcd\left(5,\frac{q-1}{p-1}\right)=1$,
we have $[x]=[b]$.
Hence,
\[
\{x\in\mathbb F_q^*:x^5\in[a]\}=[b].
\]

Since $[b]\mapsto[b^5]$ is a permutation of the projective
points, the number of projective points $[b]$ satisfying
$[b^5]\subseteq A$ equals the number of projective points
contained in $A$, namely $(|A|-1)/(p-1)$.
These projective points $[b]$ are pairwise disjoint, and each
contains exactly $p-1$ nonzero elements.
Therefore, the total number of nonzero elements $x\in\mathbb F_q$
satisfying $x^5\in A$ is
\[
    \frac{|A|-1}{p-1}\cdot(p-1)=|A|-1.
\]
Since $x=0$ also satisfies $x^5\in A$, the desired
identity follows.
\end{proof}

The following lemma is useful for us to determine the
weights in Lemma~\ref{lem:first-possible-weights} and their frequencies
in Theorem~\ref{thm:fifth-enumerators}.

\begin{lemma}\label{lem:h1-values}
Assume that $\gcd(5,(q-1)/(p-1))=1$, and let $g=\gcd(4,p-1)$.
For fixed $b\in\mathbb F_q^*$, choose $c\in\mathbb F_q^*$ and
$t\in\mathbb F_p^*$ such that $c^5=tb$. For $a\in\mathbb F_q$, let
\[
h_1(a,b)=\#\{\lambda\in\mathbb F_p^*:
             \lambda^4t\Tr(ac)=\Tr(c^2)\}.
\]
Then
\[
h_1(a,b)=
\begin{cases}
p-1, & \Tr(ac)=\Tr(c^2)=0,\\[3pt]
g,   & \Tr(ac)\Tr(c^2)\neq0
       \text{ and }
       \displaystyle
       \left(\frac{\Tr(c^2)}{t\Tr(ac)}\right)^{(p-1)/g}=1,\\[6pt]
0,   & \text{otherwise}.
\end{cases}
\]
\end{lemma}

\begin{proof}
If $\Tr(ac)=\Tr(c^2)=0$, every $\lambda\in\mathbb F_p^*$
is a solution. If exactly one of the two traces is zero,
there is no solution since $\lambda^4t\neq0$.

If both traces are nonzero, the defining equation becomes
\[
\lambda^4=\frac{\Tr(c^2)}{t\Tr(ac)}.
\]
Since $\mathbb F_p^*$ is cyclic of order $p-1$, its fourth
powers form the subgroup of order $(p-1)/g$, and each fourth
power has exactly $g$ fourth roots. Hence, the equation has
$g$ solutions if $\bigl(\Tr(c^2)/(t\Tr(ac))\bigr)^{(p-1)/g}=1$,
and no solution otherwise.
\end{proof}

\begin{lemma}\label{lem:fifth-trace-dependence}
Let the conditions and symbols be given as in
Lemma~\ref{lem:h1-values}. For each $x\in\mathbb F_q$, let
\begin{equation}\label{sptt121}
\begin{split}
\begin{cases}
\Tr(x^5y)=-\Tr(x^2),\\
\Tr(by)=-\Tr(ax).
\end{cases}
\end{split}
\end{equation}
For $x\ne0$, the two linear forms in~\eqref{sptt121} are linearly
dependent over $\mathbb F_p$ if and only if $x=\lambda c$ for some
$\lambda\in\mathbb F_p^*$. In this case, the system has a solution
$y\in\mathbb F_q$ if and only if
\[
\lambda^4t\Tr(ac)=\Tr(c^2).
\]
\end{lemma}

\begin{proof}
To count the solutions in $y$ for each fixed $x\neq0$,
we first examine whether the two $\mathbb F_p$-linear
functionals $y\mapsto\Tr(x^5y)$ and $y\mapsto\Tr(by)$
are linearly dependent.
Such a dependence holds if and only if there exist
$u,v\in\mathbb F_p$, not both zero, such that
\begin{equation*}
u\Tr(x^5y)+v\Tr(by)
=\Tr\bigl((ux^5+vb)y\bigr)=0
\end{equation*}
for every $y\in\mathbb F_q$, which is equivalent to
\[
ux^5+vb=0.
\]
 Since $x\neq0$ and $b\neq0$, we can obtain that $u\neq0$ and $v\neq0$. Hence, $x^5=-(v/u)b\in b\mathbb F_p^*$.
Conversely, if $x^5=\lambda b$ with $\lambda\in\mathbb F_p^*$,
then $\Tr(x^5y)=\lambda\Tr(by)$ for every $y\in\mathbb F_q$.
Therefore, the two $\mathbb F_p$-linear functionals
$y\mapsto\Tr(x^5y)$ and $y\mapsto\Tr(by)$ are linearly
dependent if and only if $x^5\in b\mathbb F_p^*$.

By~\eqref{eq:fifth-class-permutation}, exactly
one class maps to $[b]$. Denote this class by $[c]$ and fix a
representative $c$. Then
\[
[x^5]=[b]
\quad\Longleftrightarrow\quad
[x]=[c]
\quad\Longleftrightarrow\quad
x=\lambda c \text{ for some } \lambda\in\mathbb F_p^*.
\]
Since $c\neq0$, the $p-1$ choices of $\lambda$ give $p-1$
distinct values of $x$. Thus the two functionals are linearly
dependent for exactly these $p-1$ values of $x$ and linearly
independent for the remaining $(q-1)-(p-1)=q-p$ nonzero values.

We now determine for which of these $p-1$ values of $x$ the
system~\eqref{sptt121} has a solution $y\in\mathbb F_q$.
Since $[c^5]=[b]$, we may
write $c^5=tb$ with $t\in\mathbb F_p^*$.
For $x=\lambda c$, the equations in~\eqref{sptt121} become
\[
\lambda^2\Tr(c^2)+\lambda^5t\Tr(by)=0
\,\,\,\, \text{and} \,\,\,\,
\lambda\Tr(ac)+\Tr(by)=0.
\]
The second equation gives $\Tr(by)=-\lambda\Tr(ac)$. Substituting
this into the first equation yields
\[
\lambda^2\Tr(c^2)-\lambda^6t\Tr(ac)=0.
\]
Since $\lambda\neq0$, the system can have a solution only if
$
\lambda^4t\Tr(ac)=\Tr(c^2).
$

Conversely, suppose that this identity holds. Since $b\neq0$,
there exists $y\in\mathbb F_q$ such that
$\Tr(by)=-\lambda\Tr(ac)$. This $y$ satisfies the second
equation, and it also satisfies the first, since
\[
\lambda^2\Tr(c^2)+\lambda^5t\Tr(by)
=\lambda^2\bigl(\Tr(c^2)-\lambda^4t\Tr(ac)\bigr)=0.
\]
Hence, the two equations have a common solution if and only if
$\lambda^4t\Tr(ac)=\Tr(c^2)$.
\end{proof}

\begin{lemma}\label{lem:independent-trace-solutions}
Let $e\geq2$, $a\in\mathbb F_q$ and $b\in\mathbb F_q^*$.
For every fixed $x\in\mathbb F_q^*$ with $x^5\notin b\mathbb F_p^*$,
the system~\eqref{sptt121} has exactly $p^{e-2}$ solutions
$y\in\mathbb F_q$.
\end{lemma}

\begin{proof}
Choose $y_0\in\mathbb F_q$ such that
$\Tr(by_0)=-\Tr(ax)$, and let
\[
K=\{z\in\mathbb F_q:\Tr(bz)=0\}.
\]
By~\eqref{eq:single-trace-count} with $d=b$ and $s=0$, $|K|=p^{e-1}$. Then
\[
\Tr(by)=-\Tr(ax)
\quad\Longleftrightarrow\quad
\Tr\bigl(b(y-y_0)\bigr)=0
\quad\Longleftrightarrow\quad
y-y_0\in K.
\]
Thus, the solutions of $\Tr(by)=-\Tr(ax)$ are exactly
$y=y_0+z$ with $z\in K$. Substituting $y=y_0+z$ into
$\Tr(x^5y)=-\Tr(x^2)$ gives
\[
\Tr(x^5z)=-\Tr(x^2)-\Tr(x^5y_0).
\]

We claim that there exists $z_0\in\mathbb F_q$ such that
$\Tr(bz_0)=0$ and $\Tr(x^5z_0)\neq 0$.
Suppose otherwise. Then $\Tr(x^5z)=0$ for every $z\in K$.
Choose $w\in\mathbb F_q$ with $\Tr(bw)=1$. For any
$y\in\mathbb F_q$, set $z=y-\Tr(by)w$. Since
$
\Tr(bz)=\Tr(by)-\Tr(by)\Tr(bw)=0,
$
we have $z\in K$. Hence,
\[
0=\Tr(x^5z)=\Tr(x^5y)-\Tr(by)\Tr(x^5w).
\]
It follows that $\Tr(x^5y)=\Tr(x^5w)\Tr(by)$ for every
$y\in\mathbb F_q$. Since $x^5\notin b\mathbb F_p^*$,
this contradicts Lemma~\ref{lem:fifth-trace-dependence}, proving the claim.

Fix $s\in\mathbb F_p$. Since $\Tr(x^5z_0)\neq 0$, set
$
\lambda=\frac{s}{\Tr(x^5z_0)}\in\mathbb F_p,$ and
$z=\lambda z_0.$
Since $z_0\in K$, we have $\Tr(bz_0)=0$. Then
\[
\Tr(bz)=\Tr(b\lambda z_0)=\lambda\Tr(bz_0)=0,
\]
so $z\in K$. Moreover,
\[
\Tr(x^5z)=\lambda\Tr(x^5z_0)
=\frac{s}{\Tr(x^5z_0)}\Tr(x^5z_0)=s.
\]
Thus the map $K\to\mathbb F_p$, $z\mapsto\Tr(x^5z)$, is surjective.

Let
$
H=\{v\in K:\Tr(x^5v)=0\}.
$
For the element $z$ chosen above and any $u\in K$, we have
\[
\Tr(x^5u)=s
\quad\Longleftrightarrow\quad
\Tr\bigl(x^5(u-z)\bigr)=0
\quad\Longleftrightarrow\quad
u-z\in H.
\]
Thus, the solutions in $K$ of $\Tr(x^5u)=s$ form the coset $z+H$.
As $s$ ranges over $\mathbb F_p$, these $p$ cosets partition $K$.
Each coset has size
\[
|H|=\frac{|K|}{p}=p^{e-2}.
\]
Taking $s=-\Tr(x^2)-\Tr(x^5y_0)$, we obtain exactly $p^{e-2}$
solutions $u\in K$. Each such $u$ gives a distinct solution
$y=y_0+u$ of \eqref{sptt121}.
\end{proof}

\begin{lemma}\label{lem:first-possible-weights}
Assume~\eqref{eq:fifth-hypothesis} and let $g=\gcd(4,p-1)$.
The code $\mathcal{C}_{D_1}$ defined in~\eqref{eq:CD1} has length
$(q-1)(p^{e-1}+1)$, and its nonzero Hamming weights belong to
\[
\left\{
(p-1)p^{2e-2},\quad
(p-1)p^{2e-2}+(p-1-g)p^{e-1},\quad
(p-1)p^{2e-2}+(p-1)p^{e-1}
\right\}.
\]
\end{lemma}

\begin{proof}
It is clear that $n=|D_1|$.
The points with $x=0$ contribute $q-1$ coordinates.
For each fixed $x\in\mathbb F_q^*$, \eqref{eq:single-trace-count} with $d=x^5$ gives exactly
$p^{e-1}$ elements $y\in\mathbb F_q$ satisfying
$\Tr(x^5y)=-\Tr(x^2)$. Hence,
\[
n=q-1+(q-1)p^{e-1}.
\]

To determine the possible nonzero weights of $\mathcal{C}_{D_1}$, let $(a,b)\ne(0,0)$.
Suppose first that $b=0$. Then $a\neq0$, and the coordinate of
$\mathbf c_1(a,0)$ at $(x,y)\in D_1$ is $\Tr(ax)$.
By~\eqref{eq:single-trace-count}, for each $s\in\mathbb F_p^*$,
\[
\#\{x\in\mathbb F_q:\Tr(ax)=s\}=p^{e-1}.
\]
Summing over all $s\in\mathbb F_p^*$ gives
\[
\#\{x\in\mathbb F_q:\Tr(ax)\neq0\}
=\sum_{s\in\mathbb F_p^*}\#\{x\in\mathbb F_q:\Tr(ax)=s\}
=(p-1)p^{e-1}.
\]
For each such $x$, we have $x\neq0$ and hence $x^5\neq0$.
By the definition of $D_1$ and~\eqref{eq:single-trace-count},
\[
\#\{y\in\mathbb F_q:(x,y)\in D_1\}
=\#\{y\in\mathbb F_q:\Tr(x^5y)=-\Tr(x^2)\}
=p^{e-1}.
\]
These $p^{e-1}$ values of $y$ give distinct coordinates, all equal
to $\Tr(ax)\neq0$. Therefore,
\[
\operatorname{wt}(\mathbf c_1(a,0))
=(p-1)p^{e-1}\cdot p^{e-1}=(p-1)p^{2e-2}.
\]

Now suppose that $b\neq0$. For each $x\in\mathbb F_q$, let $N(x)$
be the number of solutions $y\in\mathbb F_q$ of~\eqref{sptt121}. Then
\[
Z_1(a,b)=\sum_{x\in\mathbb F_q}N(x)
=\#\{(x,y)\in\mathbb F_q^2:\Tr(x^2+x^5y)=\Tr(ax+by)=0\}.
\]
The pair $(0,0)$ is counted in $Z_1(a,b)$ but does not belong to $D_1$.
Thus $\mathbf c_1(a,b)$ has $Z_1(a,b)-1$ zero coordinates, so
\begin{equation}\label{eq:sss01}
\operatorname{wt}(\mathbf c_1(a,b))=n+1-Z_1(a,b).
\end{equation}

For $x=0$, the first equation in~\eqref{sptt121} holds for every $y$.
By~\eqref{eq:single-trace-count},
\[
N(0)=\#\{y\in\mathbb F_q:\Tr(by)=0\}=p^{e-1}.
\]

Let $c$, $t$, and $h_1(a,b)$ be as in Lemma~\ref{lem:h1-values}.
For $x=\lambda c$ with $\lambda\in\mathbb F_p^*$,
Lemma~\ref{lem:fifth-trace-dependence} shows that~\eqref{sptt121}
has a solution if and only if $\lambda^4t\Tr(ac)=\Tr(c^2)$.
In this case, the system reduces to $\Tr(by)=-\lambda\Tr(ac)$.
Hence, by~\eqref{eq:single-trace-count},
\[
N(\lambda c)=
\begin{cases}
p^{e-1}, & \lambda^4t\Tr(ac)=\Tr(c^2),\\[2pt]
0,       & \lambda^4t\Tr(ac)\neq\Tr(c^2).
\end{cases}
\]
Exactly $h_1(a,b)$ of the $p-1$ values of $\lambda$ give
$N(\lambda c)=p^{e-1}$. Thus,
\[
\sum_{\lambda\in\mathbb F_p^*}N(\lambda c)=h_1(a,b)p^{e-1}.
\]

For the remaining $(q-1)-(p-1)=q-p$ values of $x$,
we have $x^5\notin b\mathbb F_p^*$ by Lemma~\ref{lem:fifth-trace-dependence}.
If $e\geq2$, Lemma~\ref{lem:independent-trace-solutions} gives
$N(x)=p^{e-2}$ for each such $x$. Therefore,
\begin{equation}\label{eq:sss02}
\begin{aligned}
Z_1(a,b)
&=N(0)+\sum_{\lambda\in\mathbb F_p^*}N(\lambda c)
  +\sum_{x\in\mathbb F_q^*\setminus[c]}N(x)=p^{e-1}+h_1(a,b)p^{e-1}+(q-p)p^{e-2}\\
&=p^{2e-2}+h_1(a,b)p^{e-1}.
\end{aligned}
\end{equation}
If $e=1$, then $q=p$ and the last sum is empty. Hence,
\begin{equation}\label{eq:sss03}
Z_1(a,b)=1+h_1(a,b).
\end{equation}
Substituting~\eqref{eq:sss02} or~\eqref{eq:sss03} into~\eqref{eq:sss01}
gives, for all $e\geq1$,
\[
\operatorname{wt}(\mathbf c_1(a,b))
=(p-1)p^{2e-2}+\bigl(p-1-h_1(a,b)\bigr)p^{e-1}.
\]
By Lemma~\ref{lem:h1-values}, $h_1(a,b)\in\{p-1,g,0\}$.
Substituting these values gives the three expressions in the statement.
\end{proof}

\begin{theorem}\label{thm:fifth-enumerators}
Assume~\eqref{eq:fifth-hypothesis}, let $g=\gcd(4,p-1)$, and let
$T$ be given by~\eqref{eq:fifth-square-count}.
The code $\mathcal{C}_{D_1}$ defined in~\eqref{eq:CD1} has parameters
$
\bigl[n=p^{2e-1}+(p-1)p^{e-1}-1,2e,(p-1)p^{2e-2}\bigr].
$
Its Hamming weight enumerator is
\begin{equation}\label{eq:fifth-we}
\begin{aligned}
&1+
\bigl[q-1+p^{e-1}(T-1)\bigr]z^{(p-1)p^{2e-2}}+\frac{(q-T)(p-1)p^{e-1}}{g}
z^{(p-1)p^{2e-2}+(p-1-g)p^{e-1}}\\
&+\left[(T-1)(p-1)
 +(q-T)\left(p-\frac{p-1}{g}\right)\right]
p^{e-1}z^{(p-1)p^{2e-2}+(p-1)p^{e-1}}.
\end{aligned}
\end{equation}
\end{theorem}

\begin{proof}
By Lemma~\ref{lem:first-possible-weights}, the length is
$n=(q-1)(p^{e-1}+1)$. Write
\[
w_1=(p-1)p^{2e-2},\qquad
w_2=w_1+(p-1-g)p^{e-1},\qquad
w_3=w_1+(p-1)p^{e-1}.
\]
For $b=0$ and $a\ne0$, we have $\operatorname{wt}(\mathbf c_1(a,0))=w_1$.
For $b\ne0$, equations~\eqref{eq:sss01}--\eqref{eq:sss03} give
\begin{equation}\label{eq:first-weight-from-h}
\operatorname{wt}(\mathbf c_1(a,b))
=w_1+\bigl(p-1-h_1(a,b)\bigr)p^{e-1}\ge w_1.
\end{equation}
Thus every nonzero parameter pair gives a codeword of positive weight,
and the linear map $(a,b)\mapsto\mathbf c_1(a,b)$ is injective.
It follows that $\dim \mathcal{C}_{D_1}=2e$ and $d(\mathcal{C}_{D_1})=w_1$.

For each $b\ne0$, choose $c\in\mathbb F_q^*$ and $t\in\mathbb F_p^*$
with $c^5=tb$. By~\eqref{eq:first-weight-from-h} and the definition of $h_1(a,b)$ in Lemma~\ref{lem:h1-values},
\[
\begin{aligned}
\operatorname{wt}(\mathbf c_1(a,b))=w_1
\iff h_1(a,b)=p-1 \iff \lambda^4t\Tr(ac)=\Tr(c^2)
\end{aligned}
\]
for every $\lambda\in\mathbb F_p^*$.
Taking $\lambda=1$ gives $t\Tr(ac)=\Tr(c^2)$. With this equality,
the condition for all $\lambda$ becomes
\[
(\lambda^4-1)\Tr(c^2)=0.
\]
Since $\mathbb F_p^*$ is cyclic, $\lambda^4=1$ for all
$\lambda\in\mathbb F_p^*$ if and only if $g=p-1$.
Thus $\mathbf c_1(a,b)$ has weight $w_1$ if and only if
one of the following conditions holds.
\begin{enumerate}
\item[(i)] $b=0$ and $a\ne0$.
\item[(ii)] $b\ne0$ and $\Tr(ac)=\Tr(c^2)=0$.
\item[(iii)] $b\ne0$, $g=p-1$, and $t\Tr(ac)=\Tr(c^2)\ne0$.
\end{enumerate}

Let $A_{w_1}$ be the frequency of $w_1$.
By injectivity of
$(a,b)\mapsto\mathbf c_1(a,b)$, it suffices to count the parameter
pairs in cases~(i), (ii), and~(iii).

\emph{Case (i).} Here $b=0$ and $a$ ranges over $\mathbb F_q^*$.
Thus the number of pairs is
\[
\#\{(a,0):a\in\mathbb F_q^*\}=q-1.
\]

\emph{Case (ii).} Here $b\ne0$ and $\Tr(ac)=\Tr(c^2)=0$.
For each $b\ne0$, choose $c$ as in Lemma~\ref{lem:h1-values},
so that $[c^5]=[b]$. First count the values of $b$ for which
$\Tr(c^2)=0$. By~\eqref{eq:fifth-square-count}, the $T-1$ nonzero elements $c$ satisfying this
condition form $(T-1)/(p-1)$ classes $[c]$, since
$\Tr((\mu c)^2)=\mu^2\Tr(c^2)$ for $\mu\in\mathbb F_p^*$.
The permutation in~\eqref{eq:fifth-class-permutation} sends these classes to the
same number of classes $[b]$, each with $p-1$ elements. This gives
$\frac{T-1}{p-1}(p-1)=T-1$ choices of $b$.
For each such $b$, \eqref{eq:single-trace-count} with $d=c$ shows that $\Tr(ac)=0$ has $p^{e-1}$
solutions in $a$. Hence,
\[
\begin{aligned}
&\#\{(a,b)\in\mathbb F_q\times\mathbb F_q^*:
                  \Tr(ac)=\Tr(c^2)=0\}=\sum_{\substack{b\in\mathbb F_q^*\\ \Tr(c^2)=0}}
                \#\{a\in\mathbb F_q:\Tr(ac)=0\}
       =(T-1)p^{e-1}.
\end{aligned}
\]

\emph{Case (iii).} This case occurs only when $g=p-1$.
Of the $q-1$ nonzero values of $b$, exactly $(q-1)-(T-1)=q-T$
correspond to $\Tr(c^2)\ne0$. For each of these $b$, the equation
$\Tr(ac)=\Tr(c^2)/t$ has $p^{e-1}$ solutions in $a$ by~\eqref{eq:single-trace-count}.
Hence, the number of pairs in case~(iii) is
\[
\begin{cases}
(q-T)p^{e-1}, & g=p-1,\\
0, & g<p-1.
\end{cases}
\]

Let $\delta=1$ if $g=p-1$, and let $\delta=0$ otherwise.
Adding the three contributions gives
\begin{equation}\label{eq:first-minimum-frequency}
A_{w_1}
=q-1
 +(T-1)p^{e-1}
 +\delta(q-T)p^{e-1}.
\end{equation}
Each coordinate $(x,y)\in D_1$ gives a nonzero linear form
$(a,b)\mapsto\Tr(ax+by)$, so $d(\mathcal{C}_{D_1}^{\perp})\ge2$.
Let $N_2$ be the number of codewords of weight $w_2$ when $w_2\ne w_1$ and put $N_2=0$ when $w_2=w_1$,
since~\eqref{eq:first-minimum-frequency} already includes all words of weight $w_1$.
The total number of codewords and the first Pless power moment
\cite[p.~260]{HuffmanPless2003} give
\begin{equation}\label{eq:first-frequency-moments}
\begin{cases}
N_2+A_{w_3}=p^{2e}-1-A_{w_1},\\
w_2N_2+w_3A_{w_3}=(p-1)np^{2e-1}-w_1A_{w_1}.
\end{cases}
\end{equation}
Solving~\eqref{eq:first-frequency-moments} and substituting~\eqref{eq:first-minimum-frequency} yields
\[
\begin{aligned}
N_2
 &=\frac{w_3(p^{2e}-1-A_{w_1})+w_1A_{w_1}-(p-1)np^{2e-1}}
          {w_3-w_2}=(1-\delta)\frac{(q-T)(p-1)p^{e-1}}{g},\\
A_{w_3}
 &=p^{2e}-1-A_{w_1}-N_2=\left[(T-1)(p-1)+(q-T)\left(p-\frac{p-1}{g}\right)\right]p^{e-1}.
\end{aligned}
\]
These frequencies, together with~\eqref{eq:first-minimum-frequency}, give
\eqref{eq:fifth-we}. This completes the proofs.
\end{proof}

\begin{remark}\label{rem:first-two-weights}
Suppose that $p=3$ and $4\nmid e$, or that $p=5$ and $e\geq1$.
Then $g=\gcd(4,p-1)=p-1$, so the first two positive exponents
in~\eqref{eq:fifth-we} coincide. Combining the corresponding terms
shows that $\mathcal{C}_{D_1}$ is a two weight code with weight enumerator
\[
1+(q-1)(1+p^{e-1})z^{(p-1)p^{2e-2}}
 +(p-1)(q-1)p^{e-1}z^{(p-1)(p^{2e-2}+p^{e-1})}.
\]
This weight distribution occurs as a special case in
\cite[Table~I]{TangEtAl2016}, \cite[Sec.~3]{HeLiao2025},
\cite[Table~2]{ZhouEtAl2016}, and~\cite[Table~2]{LiBaeYang2019}.
For $p=3$ and odd $e$, it also agrees with the distribution
in~\cite[Table~II]{DingDing2015}.
\end{remark}

\begin{remark}\label{rem:first-he-liao}
For each prime $p\geq7$, Theorem~\ref{thm:fifth-enumerators} yields
an infinite family of three weight codes as $e$ varies
subject to~\eqref{eq:fifth-hypothesis}.
To the best of our knowledge, no previously reported infinite family
of $p$-ary linear codes has the same three nonzero weights with
the same multiplicities.
\end{remark}

Recall that $V=\mathbb F_q^2=\{(x,y):x,y\in\mathbb F_q\}$ is a
$2e$-dimensional vector space over $\mathbb F_p$.
By Lemma~\ref{lem:3}, to find the $r$-th generalized Hamming weight
$d_r(\mathcal{C}_{D_1})$, we maximize $|D_1\cap W|$ over all
$\mathbb F_p$-subspaces $W\leq V$ of dimension $2e-r$.
We first bound $|D_1\cap W|$ for any $W\leq V$.

\begin{lemma}\label{lem:first-subspace-bound}
Let $\gcd\left(5,\frac{q-1}{p-1}\right)=1$. For every $\mathbb F_p$-subspace
$W\leq V$, we have
\begin{equation}\label{eq:first-intersection-bound}
|D_1\cap W|\leq \frac{|W|}{p}+(p-1)p^{e-1}-1.
\end{equation}
\end{lemma}

\begin{proof}
Let
$
X=\{x\in\mathbb F_q:(x,z)\in W\text{ for some }z\in\mathbb F_q\}
$ and
$Y=\{y\in\mathbb F_q:(0,y)\in W\}.
$
The projection $(x,z)\mapsto x$ on $W$ has image $X$ and kernel
$\{0\}\times Y$. Hence, Lemma~\ref{lem:rank-nullity} gives
$\dim W=\dim X+\dim Y$, so $|W|=|X||Y|$.

Fix $x\in X$ and choose $y_x$ such that $(x,y_x)\in W$.
Since $W$ is a subspace,
\[
(x,z)\in W
\quad\Longleftrightarrow\quad (0,z-y_x)\in W
\quad\Longleftrightarrow\quad z-y_x\in Y.
\]
Thus, the possible second coordinates are exactly $z=y_x+y$ with $y\in Y$.
Substituting into $\Tr(x^2+x^5z)=0$, we have
\[
\Tr(x^5y)=-\Tr(x^2+x^5y_x),
\]
where $y\in Y$.

Put $Y^\perp=\{a\in\mathbb F_q:\Tr(ay)=0\text{ for every }y\in Y\}$
and $K=\{x\in X:x^5\in Y^\perp\}$.
If $x\in X\setminus K$, the map $y\mapsto\Tr(x^5y)$ is a nonzero
linear map from $Y$ onto $\mathbb F_p$. By Lemma~\ref{lem:rank-nullity},
each value has $|Y|/p$ preimages. If $x\in K$,
then
$\Tr(x^5y)=0$ for all  $y\in Y$.
 In this case every $y\in Y$ is a solution
when $\Tr(x^2+x^5y_x)=0$, and there are no solutions otherwise.
Summing the number of solutions in $y$ over all $x\in X$
and excluding $(0,0)$ gives
\begin{equation}\label{eq:first-section-fibers}
\begin{aligned}
|D_1\cap W|\leq (|X|-|K|)\frac{|Y|}{p}+|K||Y|-1=\frac{|W|}{p}+\frac{p-1}{p}|K||Y|-1.
\end{aligned}
\end{equation}

It remains to bound $|K|$. By Lemma~\ref{lem:fifth-power-preimage}
applied to $Y^\perp$, we have
\[
|K|\leq\bigl|\{x\in\mathbb F_q:x^5\in Y^\perp\}\bigr|
=|Y^\perp|=\frac{q}{|Y|}.
\]
Substituting $|K||Y|\leq q=p^e$ into~\eqref{eq:first-section-fibers} gives~\eqref{eq:first-intersection-bound}.
\end{proof}

\begin{lemma}\label{lem:first-max-intersection}
Let $\gcd\left(5,\frac{q-1}{p-1}\right)=1$. For $1\leq r\leq 2e$, we have
\[
\max_{\substack{W\leq V\\ \dim W=2e-r}} |D_1\cap W|
=
\begin{cases}
p^{2e-r-1}+(p-1)p^{e-1}-1, & 1\leq r\leq e,\\
p^{2e-r}-1, & e<r\leq 2e.
\end{cases}
\]
\end{lemma}

\begin{proof}
Suppose first that $1\leq r\leq e$. Since $|W|=p^{2e-r}$ for every
subspace under consideration, Lemma~\ref{lem:first-subspace-bound}
gives the first expression as an upper bound. To attain it, choose
$X_0\leq\mathbb F_q$ of dimension $e-r$ and take
$W=X_0\times\mathbb F_q$, which has dimension $2e-r$.
For $x=0$, all $q-1$ points $(0,y)$ with $y\ne 0$ belong to $D_1$.
For each nonzero $x\in X_0$, \eqref{eq:single-trace-count} gives exactly $p^{e-1}$ values of $y$ that
satisfy $\Tr(x^5y)=-\Tr(x^2)$. Hence,
\[
|D_1\cap W|=(q-1)+(p^{e-r}-1)p^{e-1}
           =p^{2e-r-1}+(p-1)p^{e-1}-1.
\]

Now suppose that $e<r\leq 2e$. Since $(0,0)\notin D_1$, every
$W$ of dimension $2e-r$ satisfies $|D_1\cap W|\leq p^{2e-r}-1$.
Here $0\leq 2e-r<e$, so we can choose $Y_0\leq\mathbb F_q$ of
dimension $2e-r$. For $W=\{0\}\times Y_0$ the trace condition
holds at every point, giving $D_1\cap W=W\setminus\{(0,0)\}$.
Thus this upper bound is attained as well.
\end{proof}

\begin{theorem}\label{thm:fifth-ghw}
Under~\eqref{eq:fifth-hypothesis}, the generalized Hamming weights
of the code $\mathcal{C}_{D_1}$ defined in~\eqref{eq:CD1} are
\begin{equation}\label{eq:fifth-ghw}
d_r(\mathcal{C}_{D_1})=\begin{cases}
p^{2e-1}-p^{2e-r-1},&1\leq r\leq e,\\
n+1-p^{2e-r},&e<r\leq2e.
\end{cases}
\end{equation}
\end{theorem}

\begin{proof}
By Theorem~\ref{thm:fifth-enumerators}, $\mathcal{C}_{D_1}$ has dimension $2e$
and length $n=p^{2e-1}+(p-1)p^{e-1}-1$. Thus~\eqref{eq:1} in Lemma~\ref{lem:3} gives
\begin{equation}\label{eq:first-ghw-intersection}
d_r(\mathcal{C}_{D_1})=n-\max_{\substack{W\leq V\\ \dim W=2e-r}}|D_1\cap W|.
\end{equation}
Substituting the two maxima from Lemma~\ref{lem:first-max-intersection}
into~\eqref{eq:first-ghw-intersection} and using the value of $n$ yields~\eqref{eq:fifth-ghw}.
\end{proof}

\begin{example}
Let $p=13$ and $e=2$. By Theorem~\ref{thm:fifth-enumerators}, $\mathcal{C}_{D_1}$ is a three weight
$[2352,4,2028]_{13}$ linear code with weight enumerator
\[
1+168z^{2028}+6552z^{2132}+21840z^{2184}.
\]
Equation~\eqref{eq:fifth-ghw} gives
\[
d_1=2028,\qquad d_2=2184,\qquad d_3=2340,\qquad d_4=2352.
\]
\end{example}

\begin{example}
Let $p=11$ and $e=2$. By Theorem~\ref{thm:fifth-enumerators}, the code $\mathcal{C}_{D_1}$ is a three weight $[1440,4,1210]_{11}$ linear code
with weight enumerator
\[
1+340z^{1210}+5500z^{1298}+8800z^{1320}.
\]
Equation~\eqref{eq:fifth-ghw} gives
\[
d_1=1210,\qquad d_2=1320,\qquad d_3=1430,\qquad d_4=1440.
\]
\end{example}

\begin{theorem}\label{thm:first-minimal}
Let $\gcd\left(5,\frac{q-1}{p-1}\right)=1$. The code $\mathcal{C}_{D_1}$ is minimal if and only if $e\geq2$.
\end{theorem}

\begin{proof}
Suppose first that $e\ge 2$. By Lemma~\ref{lem:first-possible-weights},
\[
\frac{w_{\min}}{w_{\max}}
\ge
\frac{(p-1)p^{2e-2}}
     {(p-1)p^{2e-2}+(p-1)p^{e-1}}
=
\frac{p^{e-1}}{p^{e-1}+1}
>
\frac{p-1}{p}.
\]
Hence, $\mathcal{C}_{D_1}$ is minimal by the Ashikhmin Barg
criterion~\cite{AshikhminBarg1998}.

Now suppose that $e=1$. Then
\[
D_1=\{(0,t):t\in\mathbb F_p^*\}
    \cup\{(t,-t^{-3}):t\in\mathbb F_p^*\}.
\]
Order the coordinates by listing the points $(0,t)$ first and the
points $(t,-t^{-3})$ second, with $t=1,\ldots,p-1$ in each block.
Since the coordinate of $\mathbf c_1(a,b)$ at $(x,y)$ is $ax+by$,
we have
\[
\begin{aligned}
\mathbf c_1(1,0)
  &=\bigl(\,0,\ldots,0      &{}\mid{}& 1,2,\ldots,p-1\,\bigr),\\
\mathbf c_1(0,1)
  &=\bigl(\,1,2,\ldots,p-1  &{}\mid{}& -1,-2^{-3},\ldots,-(p-1)^{-3}\,\bigr).
\end{aligned}
\]
Thus,
\[
\operatorname{Supp}\bigl(\mathbf c_1(1,0)\bigr)
=\{p,\ldots,2p-2\}
\subsetneq
\{1,\ldots,2p-2\}
=\operatorname{Supp}\bigl(\mathbf c_1(0,1)\bigr).
\]
Hence, $\mathbf c_1(0,1)$ is not a minimal codeword, and therefore
$\mathcal{C}_{D_1}$ is not minimal.
\end{proof}

\subsection{The Second Family of Linear Codes}\label{sec:second}

The second family of $p$-ary linear codes is given by
\[
\mathcal{C}_{D_2}=\bigl\{(\Tr(ax+by))_{(x,y)\in D_2}:
a,b\in\mathbb F_q\bigr\},
\]
where
\[
D_2=\bigl\{(x,y)\in\mathbb F_q^2\setminus\{(0,0)\}:
             \Tr(x+x^2y)=0\bigr\}.
\]
For $a,b\in\mathbb F_q$, write
$\mathbf c_2(a,b)=(\Tr(ax+by))_{(x,y)\in D_2}$.
For $b\ne0$, define
\begin{align}
S_b
&=\{x\in\mathbb F_q^*:x^2\in b\mathbb F_p^*\},
\label{eq:second-Sb}
\end{align}
and
\begin{align}
h_2(a,b)
&=\bigl|\{x\in S_b:(x^2/b)\Tr(ax)=\Tr(x)\}\bigr|.
\label{eq:second-h2}
\end{align}

\begin{lemma}\label{lem:second-trace-count}
The code $\mathcal{C}_{D_2}$ has length $n=(q-1)(p^{e-1}+1)$.
For $(a,b)\ne(0,0)$, we have
\[
\operatorname{wt}(\mathbf c_2(a,b))=
\begin{cases}
(p-1)p^{2e-2},
  & b=0,\\
(p-1)p^{2e-2}+(p-1-h_2(a,b))p^{e-1},
  & e\text{ odd},\ b\ne0,\\
(p-1)(p^{2e-2}+p^{e-1}-p^{e-2}),
  & e\text{ even},\ b\text{ nonsquare},\\
(p-1)(p^{2e-2}+p^{e-1}+p^{e-2})-h_2(a,b)p^{e-1},
  & e\text{ even},\ b\text{ a nonzero square},
\end{cases}
\]
where $h_2(a,b)$ is given in (\ref{eq:second-h2}).
\end{lemma}

\begin{proof}
We first compute the length of $\mathcal{C}_{D_2}$. The pair $(0,0)$ satisfies
the defining equation but is excluded from $D_2$. By the orthogonality
relations,
\[
\begin{aligned}
n+1
&=\frac1p\sum_{u\in\mathbb F_p}\sum_{x,y\in\mathbb F_q}
  \chi\bigl(u(x+x^2y)\bigr)=\frac1p\sum_{u\in\mathbb F_p}\sum_{x\in\mathbb F_q}
  \chi(ux)\sum_{y\in\mathbb F_q}\chi(ux^2y)\\
&=\frac{q}{p}\sum_{u\in\mathbb F_p}
  \sum_{\substack{x\in\mathbb F_q\\ux^2=0}}\chi(ux)
 =\frac{q}{p}(q+p-1).
\end{aligned}
\]
The inner sum is $q$ for $u=0$ and $1$ otherwise. Hence, $n=(q-1)(p^{e-1}+1)$.

We now determine the possible weights of $\mathcal{C}_{D_2}$. Fix
$(a,b)\ne(0,0)$. For each $x\in\mathbb F_q$, let $N(x)$ be the
number of $y\in\mathbb F_q$ satisfying
\begin{equation}\label{eq:second-trace-system}
\Tr(x^2y)=-\Tr(x)\qquad \text{and}\qquad \Tr(by)=-\Tr(ax).
\end{equation}
Since $\sum_{x\in\mathbb F_q}N(x)$ includes $(0,0)$, we have
\[
\operatorname{wt}(\mathbf c_2(a,b))
=n+1-\sum_{x\in\mathbb F_q}N(x).
\]
Applying character orthogonality to both equations
in~\eqref{eq:second-trace-system} gives
\[
\begin{aligned}
N(x)
&=\frac1{p^2}\sum_{u,v\in\mathbb F_p}\sum_{y\in\mathbb F_q}
  \chi\bigl(u(x+x^2y)+v(ax+by)\bigr)=\frac1{p^2}\sum_{u,v\in\mathbb F_p}\chi\bigl((u+va)x\bigr)
  \sum_{y\in\mathbb F_q}\chi\bigl((ux^2+vb)y\bigr)\\
&=\frac{q}{p^2}
  \sum_{\substack{u,v\in\mathbb F_p\\ux^2+vb=0}}
  \chi\bigl((u+va)x\bigr).
\end{aligned}
\]

\emph{Case (i).} Let $b=0$. Then $a\ne0$ and $ux^2+vb=0$ reduces
to $ux^2=0$. Thus $x$ is arbitrary for $u=0$, and $x=0$ for $u\ne0$.
Separating these two cases gives
\[
\begin{aligned}
\sum_{x\in\mathbb F_q}N(x)
&=\frac{q}{p^2}\left(
  \sum_{v\in\mathbb F_p}\sum_{x\in\mathbb F_q}\chi(vax)
  +\sum_{u\in\mathbb F_p^*}\sum_{v\in\mathbb F_p}1\right)=\frac{q}{p^2}\bigl(q+p(p-1)\bigr)
 =p^{2e-2}+(p-1)p^{e-1},
\end{aligned}
\]
where $\sum_{x\in\mathbb F_q}\chi(vax)$ equals $q$ for $v=0$ and
$0$ for $v\ne0$. Thus,
\[
\operatorname{wt}(\mathbf c_2(a,0))
=n+1-p^{2e-2}-(p-1)p^{e-1}=(p-1)p^{2e-2}.
\]

\emph{Case (ii).} Let $b\ne0$. For $x=0$, the condition $ux^2+vb=0$
gives $v=0$, so $N(0)=q/p$. If $x\in\mathbb F_q^*\setminus S_b$,
then $x^2/b\notin\mathbb F_p$ by~\eqref{eq:second-Sb}. Hence,
$ux^2+vb=0$ holds only for $u=v=0$, and
\[
N(x)=\frac{q}{p^2}=p^{e-2}.
\]
For $x\in S_b$, each $u\in\mathbb F_p$ gives exactly one
$v=-ux^2/b\in\mathbb F_p$. Since $x^2/b\in\mathbb F_p^*$, we obtain
\[
\begin{aligned}
N(x)
&=\frac{q}{p^2}\sum_{u\in\mathbb F_p}
  \zeta_p^{u\left(\Tr(x)-(x^2/b)\Tr(ax)\right)}=\begin{cases}
q/p, & (x^2/b)\Tr(ax)=\Tr(x),\\
0, & (x^2/b)\Tr(ax)\ne\Tr(x).
\end{cases}
\end{aligned}
\]
By~\eqref{eq:second-h2}, exactly $h_2(a,b)$ elements of $S_b$ give
$N(x)=q/p$. Therefore,
\[
\begin{aligned}
\sum_{x\in\mathbb F_q}N(x)
&=N(0)+\sum_{x\in\mathbb F_q^*\setminus S_b}N(x)
  +\sum_{x\in S_b}N(x)=\frac{q}{p}+(q-1-|S_b|)\frac{q}{p^2}
  +h_2(a,b)\frac{q}{p}.
\end{aligned}
\]
It follows that
\begin{equation}\label{eq:second-weight-before-parity}
\begin{aligned}
\operatorname{wt}(\mathbf c_2(a,b))
&=n+1-\frac{q}{p^2}\bigl(q+p-1-|S_b|+p h_2(a,b)\bigr)\\
&=(p-1)p^{2e-2}+\bigl(p-1-h_2(a,b)\bigr)p^{e-1}
  +\bigl(|S_b|-(p-1)\bigr)p^{e-2}.
\end{aligned}
\end{equation}

It remains to determine $|S_b|$. For each $t\in\mathbb F_p^*$,
the equation $x^2=tb$ has $1+\eta_q(tb)$ solutions in $\mathbb F_q$.
By~\eqref{eq:second-Sb} and~\eqref{eq:quadratic-character-restriction},
\begin{equation}\label{eq:second-Sb-size}
\begin{aligned}
|S_b|
&=\sum_{t\in\mathbb F_p^*}\bigl(1+\eta_q(tb)\bigr)
 =p-1+\eta_q(b)\sum_{t\in\mathbb F_p^*}\eta_p(t)^e\\
&=\begin{cases}
p-1,    & e\text{ odd},\\
0,      & e\text{ even},\ b\text{ nonsquare},\\
2(p-1), & e\text{ even},\ b\text{ a nonzero square}.
\end{cases}
\end{aligned}
\end{equation}
Substituting~\eqref{eq:second-Sb-size} into~\eqref{eq:second-weight-before-parity}
and noting that $h_2(a,b)=0$ when $S_b=\varnothing$ gives the stated weights.
\end{proof}

\begin{lemma}\label{lem:6}
Suppose that $e$ is odd. The map $[x]\mapsto[x^2]$ permutes the
projective points of $\mathbb F_q$ over $\mathbb F_p$. In particular,
for any $\mathbb F_p$-subspace $H\leq\mathbb F_q$,
\[
\bigl|\{x\in\mathbb F_q:x^2\in H\}\bigr|=|H|.
\]
\end{lemma}

\begin{proof}
The quotient $\mathbb F_q^*/\mathbb F_p^*$ is cyclic of odd order
$1+p+\cdots+p^{e-1}$, so squaring permutes its elements.
Each of the $(|H|-1)/(p-1)$ projective points in $H$ therefore has
one preimage, with $p-1$ nonzero representatives. Including $x=0$
gives the asserted count.
\end{proof}

\begin{lemma}\label{lem:second-odd-h2-values}
Let $e$ be odd, $a\in\mathbb F_q$, and $b\in\mathbb F_q^*$.
Choose $c_b\in S_b$, so that $c_b^2/b\in\mathbb F_p^*$.
Then the number $h_2(a,b)$ in~\eqref{eq:second-h2} is given by
\[
h_2(a,b)=
\begin{cases}
p-1, & \Tr(c_b)=\Tr(ac_b)=0,\\[2pt]
2, & \Tr(ac_b)\ne0\text{ and }
     \dfrac{b\Tr(c_b)}{c_b^2\Tr(ac_b)}
       \text{ is a nonzero square in }\mathbb F_p,\\[5pt]
0, & \text{otherwise}.
\end{cases}
\]
\end{lemma}

\begin{proof}
By Lemma~\ref{lem:6}, there is exactly one projective point $[c_b]$
with $[c_b^2]=[b]$. Thus $S_b=c_b\mathbb F_p^*$ by~\eqref{eq:second-Sb}.
Substituting $x=\lambda c_b$ in~\eqref{eq:second-h2} gives
\begin{equation}\label{eq:second-odd-roots}
\begin{aligned}
h_2(a,b)
&=\#\{x\in S_b:(x^2/b)\Tr(ax)=\Tr(x)\}=\#\left\{\lambda\in\mathbb F_p^*:
 \lambda^2\Tr(ac_b)=\frac{b}{c_b^2}\Tr(c_b)\right\}.
\end{aligned}
\end{equation}

If $\Tr(c_b)=0$ and $\Tr(ac_b)=0$, then every $\lambda\in\mathbb F_p^*$
satisfies the equation. Thus $h_2(a,b)=p-1$.

If exactly one of $\Tr(c_b)$ and $\Tr(ac_b)$ is zero, then the equation
has no nonzero solution. Thus $h_2(a,b)=0$.

If $\Tr(c_b)\ne0$ and $\Tr(ac_b)\ne0$, then
\eqref{eq:second-odd-roots} gives
\[
h_2(a,b)=\#\left\{\lambda\in\mathbb F_p^*:
\lambda^2=\frac{b\Tr(c_b)}{c_b^2\Tr(ac_b)}\right\}.
\]
If $b\Tr(c_b)/(c_b^2\Tr(ac_b))$ is a square in $\mathbb F_p^*$, then the
equation has exactly two solutions because $p$ is odd. In this case,
$h_2(a,b)=2$. If the fraction is a nonsquare, then the equation has
no solution, so $h_2(a,b)=0$.
\end{proof}

\begin{theorem}\label{thm:5}
Let $e$ be odd. Then $\mathcal{C}_{D_2}$ has parameters
$\bigl[(q-1)(p^{e-1}+1),\,2e,\,(p-1)p^{2e-2}\bigr]_p$
and weight enumerator
\begin{equation}\label{eq:22}
\begin{aligned}
&1+\bigl(p^{2e-2}+(p-1)p^{e-1}-1\bigr)z^{(p-1)p^{2e-2}}+\frac{(p-1)^2p^{2e-2}}{2}\,
 z^{(p-1)p^{2e-2}+(p-3)p^{e-1}}\\
&+\left(\frac{(p-1)(p+3)p^{2e-2}}{2}-(p-1)p^{e-1}\right)
 z^{(p-1)p^{2e-2}+(p-1)p^{e-1}}.
\end{aligned}
\end{equation}
\end{theorem}

\begin{proof}
From Lemmas~\ref{lem:second-trace-count} and \ref{lem:second-odd-h2-values}, the parameters of $\mathcal{C}_{D_2}$ can be obtained. In the following, we determine its
weight enumerator.

By Lemma~\ref{lem:second-trace-count},
for $(a,b)\ne(0,0)$ we have
\begin{equation}\label{eq:second-odd-weight-count}
\operatorname{wt}(\mathbf c_2(a,b))=
\begin{cases}
(p-1)p^{2e-2}, & b=0,\\
(p-1)p^{2e-2}+\bigl(p-1-h_2(a,b)\bigr)p^{e-1}, & b\ne0.
\end{cases}
\end{equation}
For each $b\in\mathbb F_q^*$, choose an element $c_b\in S_b$, where
$S_b$ is defined in~\eqref{eq:second-Sb}. Thus $c_b$ is a nonzero
element of $\mathbb F_q$ such that $c_b^2=t b$ for some
$t\in\mathbb F_p^*$.

Recall that $[c]=c\mathbb F_p^*$ for $c\ne0$. For any
$c\in\mathbb F_q^*$, we have
\[
c\in S_b
\quad\Longleftrightarrow\quad
c^2/b\in\mathbb F_p^*
\quad\Longleftrightarrow\quad
[c^2]=[b].
\]
Since $e$ is odd, Lemma~\ref{lem:6} shows that $[c]\mapsto[c^2]$
is a permutation. Hence $[c_b]$ is the unique class mapped to $[b]$,
and $S_b=[c_b]=c_b\mathbb F_p^*$.

We now count the elements $b\in\mathbb F_q^*$ for which
$\Tr(c_b)=0$. By~\eqref{eq:single-trace-count} with $d=1$, the kernel of $\Tr$ has $p^{e-1}$ elements, so exactly $p^{e-1}-1$ nonzero elements $c$ satisfy
$\Tr(c)=0$. For each such $c$, all $p-1$ elements of $[c]$
have trace zero. These nonzero elements therefore form
$(p^{e-1}-1)/(p-1)$ distinct classes $[c]$.

Fix one of these classes $[c]$. The elements $b$ corresponding to
this class are precisely
\[
b\in[c^2]=\{t c^2:t\in\mathbb F_p^*\}.
\]
Since $c^2\ne0$, the $p-1$ choices of $t$ give $p-1$ distinct
values of $b$. Also, distinct classes $[c]$ give distinct classes
$[c^2]$ by Lemma~\ref{lem:6}, so each such $b$ is counted once.
It follows that
\begin{equation}\label{eq:second-odd-b-counts}
\begin{aligned}
\#\{b\ne0:\Tr(c_b)=0\}&=p^{e-1}-1,\\
\#\{b\ne0:\Tr(c_b)\ne0\}&=(q-1)-(p^{e-1}-1)=(p-1)p^{e-1}.
\end{aligned}
\end{equation}
For each fixed $b\ne0$, \eqref{eq:single-trace-count} with $d=c_b$ gives
\begin{equation}\label{eq:second-odd-a-count}
\#\{a\in\mathbb F_q:\Tr(ac_b)=t\}=p^{e-1}
\qquad\text{for every }t\in\mathbb F_p.
\end{equation}

Let $w(a,b)=\operatorname{wt}(\mathbf c_2(a,b))$.
By Lemma~\ref{lem:second-odd-h2-values} and
\eqref{eq:second-odd-weight-count}, \eqref{eq:second-odd-b-counts},
and~\eqref{eq:second-odd-a-count}, we have
\[
w(a,b)=
\left\{
\begin{array}{@{}lll@{}}
(p-1)p^{2e-2}, & q-1\text{ times}, & \text{if } b=0,\ a\ne0,\\[3pt]
(p-1)p^{2e-2}, & (p^{e-1}-1)p^{e-1}\text{ times}, &
\text{if } b\ne0,\ \Tr(c_b)=\Tr(ac_b)=0.
\end{array}
\right.
\]
In these two cases together, when $(a,b)$ runs over $\mathbb{F}_{q}^2$,
\[(p-1)p^{2e-2}\,\, \text{occurs}\,\,
(q-1)+(p^{e-1}-1)p^{e-1}
=p^{2e-2}+(p-1)p^{e-1}-1\,\,
\text{times}.\]

Next, fix $b\ne0$ with $\Tr(c_b)\ne0$ and write $t=\Tr(ac_b)$.
As $t$ runs through $\mathbb F_p^*$,
$
\frac{b\Tr(c_b)}{c_b^2t}
$
takes each value in $\mathbb F_p^*$ exactly once. And for
$(p-1)/2$ values of $t$, $\frac{b\Tr(c_b)}{c_b^2t}$ is a square. In this case,
Lemma~\ref{lem:second-odd-h2-values} gives $h_2(a,b)=2$,
so~\eqref{eq:second-odd-weight-count}, \eqref{eq:second-odd-b-counts},
and~\eqref{eq:second-odd-a-count} give the contribution
\[  (p-1)p^{2e-2}+(p-3)p^{e-1} \,\, \text{occurs}\,\,
(p-1)p^{e-1}\cdot\frac{p-1}{2}\cdot p^{e-1}
=\frac{(p-1)^2p^{2e-2}}{2}
\,\,
\text{times}.\]

For every remaining nonzero pair, $b\ne0$ and
Lemma~\ref{lem:second-odd-h2-values} gives $h_2(a,b)=0$.
By~\eqref{eq:second-odd-weight-count}, the weight $(p-1)p^{2e-2}+(p-1)p^{e-1}$ occurs
\[
\begin{aligned}
&q^2-1-\bigl(p^{2e-2}+(p-1)p^{e-1}-1\bigr)
       -\frac{(p-1)^2p^{2e-2}}{2}=\frac{(p-1)(p+3)p^{2e-2}}{2}-(p-1)p^{e-1}
\end{aligned}
\]
times. From all the cases, we obtain \eqref{eq:22}.
\end{proof}

\begin{remark}
When $p=3$, the first two weight terms in~\eqref{eq:22}
have the same exponent $2\cdot3^{2e-2}$. Adding their coefficients gives
\[
\begin{aligned}
&1+\bigl(3^{2e-1}+2\cdot3^{e-1}-1\bigr)z^{2\cdot3^{2e-2}}+\bigl(2\cdot3^{2e-1}-2\cdot3^{e-1}\bigr)
 z^{2\cdot3^{2e-2}+2\cdot3^{e-1}}.
\end{aligned}
\]
\end{remark}

Recall from~\eqref{eq:second-Sb} and~\eqref{eq:second-h2} that,
for $a\in\mathbb F_q$ and $b\in\mathbb F_q^*$,
\[
S_b=\{x\in\mathbb F_q^*:x^2\in b\mathbb F_p^*\},\qquad
h_2(a,b)=\#\{x\in S_b:(x^2/b)\Tr(ax)=\Tr(x)\}.
\]
For even $e$, \eqref{eq:second-Sb-size} gives $|S_b|=0$ for
nonsquare $b$ and $|S_b|=2(p-1)$ for nonzero square $b$.
The following lemma gives the frequencies of $h_2(a,b)$ in the latter case.

\begin{lemma}\label{lem:second-even-counts}
Let $q=p^e$, where $p$ is an odd prime and $e\ge 2$ is even.
As $a$ ranges over $\mathbb F_q$ and $b$ ranges over the nonzero
squares in $\mathbb F_q$, the six contributions to the distribution
of $h_2(a,b)$ are
\begin{equation}\label{eq:even-h-polynomial}
h_2(a,b)=
\left\{
\begin{array}{@{}ll@{}}
0, &
\dfrac{(p-1)^2p^{e-2}}{8}\bigl((p+3)^2p^{e-2}-4\bigr)\text{ times},\\[6pt]
2, &
\dfrac{(p-1)^3(p+3)p^{2e-4}}{4}\text{ times},\\[6pt]
4, &
\dfrac{(p-1)^4p^{2e-4}}{8}\text{ times},\\[6pt]
p-1, &
\dfrac{(p-1)p^{e-2}}{2}\bigl((p+3)p^{e-2}-2\bigr)\text{ times},\\[6pt]
p+1, &
\dfrac{(p-1)^2p^{2e-4}}{2}\text{ times},\\[6pt]
2(p-1), &
\dfrac{p^{e-2}(p^{e-2}-1)}{2}\text{ times}.
\end{array}
\right.
\end{equation}
\end{lemma}

\begin{proof}
Let $b=c^2$ with $c\in\mathbb F_q^*$. Choose a nonsquare
$\nu\in\mathbb F_p^*$ and $\theta\in\mathbb F_{p^2}$ such that
$\theta^2=\nu$. Since $e$ is even, $\theta\in\mathbb F_q$.
By~\eqref{eq:second-Sb}, both $c\mathbb F_p^*$ and
$\theta c\mathbb F_p^*$ are contained in $S_b$. They are disjoint
since $\theta\notin\mathbb F_p$, and together they contain
$2(p-1)=|S_b|$ elements by~\eqref{eq:second-Sb-size}. Thus
\[
S_b=c\mathbb F_p^*\cup\theta c\mathbb F_p^*.
\]
Substituting $x=\lambda c$ and $x=\lambda\theta c$ in~\eqref{eq:second-h2}, respectively,
 we obtain
\begin{equation}\label{eq:second-even-lambda-count}
\begin{aligned}
h_2(a,c^2)
={}&\#\{\lambda\in\mathbb F_p^*:
             \lambda^2\Tr(ac)=\Tr(c)\}+\#\{\lambda\in\mathbb F_p^*:
             \lambda^2\nu\Tr(a\theta c)=\Tr(\theta c)\}.
\end{aligned}
\end{equation}

Let $s,t\in\mathbb F_p$. By the character orthogonality
relations in Section~\ref{sec:characters},
\begin{equation}\label{eq:second-trace-pair-count}
\begin{aligned}
\#\{c\in\mathbb F_q:\Tr(c)=s,\ \Tr(\theta c)=t\}&=\frac{1}{p^2}\sum_{c\in\mathbb F_q}
  \sum_{i,j\in\mathbb F_p}
  \zeta_p^{i(\Tr(c)-s)+j(\Tr(\theta c)-t)}\\
&=\frac{1}{p^2}\sum_{i,j\in\mathbb F_p}\zeta_p^{-is-jt}
  \sum_{c\in\mathbb F_q}\zeta_p^{\Tr((i+j\theta)c)}
  =\frac{q}{p^2}=p^{e-2}.
\end{aligned}
\end{equation}
Indeed, $i+j\theta=0$ if and only if $i=j=0$, since
$\theta\notin\mathbb F_p$. Thus the inner sum is $q$ when
$i=j=0$ and is $0$ otherwise.

For fixed $c\ne0$, we apply the same orthogonality relations as in
\eqref{eq:second-trace-pair-count}. Since $c(i+j\nu\theta)=0$ for
$i,j\in\mathbb F_p$ only when $i=j=0$, we obtain
\begin{equation}\label{eq:second-coefficient-pair-count}
\begin{aligned}
\#\{a\in\mathbb F_q:\Tr(ac)=s,\ \nu\Tr(a\theta c)=t\}=p^{e-2}.
\end{aligned}
\end{equation}

Fix $c\in\mathbb F_q^*$. In cases~(i)--(iii), each frequency counts the
values of $a\in\mathbb F_q$ for which~\eqref{eq:second-even-lambda-count}
gives the indicated value of $h_2(a,c^2)$.

\emph{Case (i).} Suppose that $\Tr(c)=\Tr(\theta c)=0$.
Write $s=\Tr(ac)$ and $t=\nu\Tr(a\theta c)$. For $\lambda\in\mathbb F_p^*$,
$\lambda^2s=0$ holds exactly when $s=0$, and $\lambda^2t=0$ holds
exactly when $t=0$. Thus each zero in $(s,t)$ contributes $p-1$
to $h_2(a,c^2)$. There are $(p-1)^2$ pairs $(s,t)$ with
both entries nonzero, $2(p-1)$ with exactly one zero, and one
with both zero. Each pair occurs for $p^{e-2}$ values of $a$
by~\eqref{eq:second-coefficient-pair-count}. Thus
\begin{equation}\label{eq:second-even-case-i}
h_2(a,c^2)=
\begin{cases}
0,      & (p-1)^2p^{e-2}\text{ times},\\
p-1,    & 2(p-1)p^{e-2}\text{ times},\\
2(p-1), & p^{e-2}\text{ times}.
\end{cases}
\end{equation}

\emph{Case (ii).} Suppose that exactly one of $\Tr(c)$ and
$\Tr(\theta c)$ is zero.
First suppose that $\Tr(c)\ne0$ and $\Tr(\theta c)=0$.
The equation $\lambda^2\Tr(ac)=\Tr(c)$ takes the form $t\lambda^2=s$,
where $t=\Tr(ac)$ and $s=\Tr(c)\ne0$. As $t$ runs through $\mathbb F_p^*$,
$s/t$ takes each value in $\mathbb F_p^*$ exactly once. Thus the equation
$t\lambda^2=s$ has two solutions in $\mathbb F_p^*$ for $(p-1)/2$
values of $t$ and no solution for the remaining $(p+1)/2$ values
of $t$ in $\mathbb F_p$, including $t=0$.
The equation $\lambda^2\nu\Tr(a\theta c)=0$ has $p-1$ nonzero
solutions when $\nu\Tr(a\theta c)=0$ and no nonzero solution
for the other $p-1$ values of $\nu\Tr(a\theta c)$.
If $\Tr(c)=0$ and $\Tr(\theta c)\ne0$, the same counts apply to
$\lambda^2\nu\Tr(a\theta c)=\Tr(\theta c)$ and $\lambda^2\Tr(ac)=0$,
respectively.
By~\eqref{eq:second-coefficient-pair-count}, each pair of coefficient values
occurs for $p^{e-2}$ choices of $a$. Hence
\begin{equation}\label{eq:second-even-case-ii}
h_2(a,c^2)=
\begin{cases}
0,   & (p-1)\dfrac{p+1}{2}\,p^{e-2}\text{ times},\\[3pt]
2,   & (p-1)\dfrac{p-1}{2}\,p^{e-2}\text{ times},\\[3pt]
p-1, & \dfrac{p+1}{2}\,p^{e-2}\text{ times},\\[3pt]
p+1, & \dfrac{p-1}{2}\,p^{e-2}\text{ times}.
\end{cases}
\end{equation}

\emph{Case (iii).} Suppose that $\Tr(c)\ne0$ and $\Tr(\theta c)\ne0$.
As in case~(ii), each equation in~\eqref{eq:second-even-lambda-count}
has two solutions in $\mathbb F_p^*$ for $(p-1)/2$ values of its
coefficient and no solution for the remaining $(p+1)/2$ values.
According as neither, exactly one, or both of the equations have
two solutions, \eqref{eq:second-coefficient-pair-count} gives
\begin{equation}\label{eq:second-even-case-iii}
h_2(a,c^2)=
\begin{cases}
0, & \left(\dfrac{p+1}{2}\right)^2p^{e-2}\text{ times},\\[4pt]
2, & 2\cdot\dfrac{p-1}{2}\cdot\dfrac{p+1}{2}\,p^{e-2}\text{ times},\\[4pt]
4, & \left(\dfrac{p-1}{2}\right)^2p^{e-2}\text{ times}.
\end{cases}
\end{equation}

We now let $c$ range over $\mathbb F_q^*$. There is one pair
$(s,t)\in\mathbb F_p^2$ with both entries zero, $2(p-1)$ with exactly one
zero, and $(p-1)^2$ with both entries nonzero. By~\eqref{eq:second-trace-pair-count}, each
trace pair occurs for $p^{e-2}$ elements of $\mathbb F_q$. Excluding $c=0$
in case~(i), the numbers of choices of $c$ are
\[
p^{e-2}-1,\qquad 2(p-1)p^{e-2},\qquad (p-1)^2p^{e-2},
\]
respectively. Multiplying the frequencies in~\eqref{eq:second-even-case-i},
\eqref{eq:second-even-case-ii}, and~\eqref{eq:second-even-case-iii} by
these respective numbers and adding gives the counts of pairs $(a,c)$.
Each nonzero square $b$ has two square roots $c$ and $-c$, so we divide
these counts by two to count the pairs $(a,b)$. In particular, $h_2(a,b)=0$ occurs
\[
\begin{aligned}
&\frac{p^{e-2}}{2}\left((p^{e-2}-1)(p-1)^2
       +2(p-1)p^{e-2}\frac{(p-1)(p+1)}{2}
       +(p-1)^2p^{e-2}\left(\frac{p+1}{2}\right)^2\right)\\
&\qquad=\frac{(p-1)^2p^{e-2}}{8}\bigl((p+3)^2p^{e-2}-4\bigr)
\end{aligned}
\]
times.
Applying this sum to the rows for $2,4,p-1,p+1$, and $2(p-1)$ gives the other
five contributions in~\eqref{eq:even-h-polynomial}.
\end{proof}

\begin{theorem}\label{thm:second-even}
Let $e\geq2$ be even and
\begin{equation}\label{eq:dds33}
A=(p-1)(p^{2e-2}+p^{e-1}+p^{e-2}).
\end{equation}
Then $C_{D_2}$ has parameters
$\bigl[(q-1)(p^{e-1}+1),\,2e]_p$.
Its weight enumerator is
\begin{equation}\label{eq:second-even-we}
\begin{aligned}
&1+(q-1)z^{(p-1)p^{2e-2}}
 +\frac{q(q-1)}{2}z^{(p-1)(p^{2e-2}+p^{e-1}-p^{e-2})}+\frac{(p-1)^2p^{e-2}}{8}\bigl((p+3)^2p^{e-2}-4\bigr)z^{A}\\
& +\frac{(p-1)^3(p+3)p^{2e-4}}{4}z^{A-2p^{e-1}}+\frac{(p-1)p^{e-2}}{2}\bigl((p+3)p^{e-2}-2\bigr)
  z^{A-(p-1)p^{e-1}}\\
&+\frac{(p-1)^2p^{2e-4}}{2}z^{A-(p+1)p^{e-1}}+\frac{p^{e-2}(p^{e-2}-1)}{2}z^{A-2(p-1)p^{e-1}}+\frac{(p-1)^4p^{2e-4}}{8}z^{A-4p^{e-1}}.
\end{aligned}
\end{equation}
\end{theorem}

\begin{proof}
We apply the weight formula in Lemma~\ref{lem:second-trace-count}
to three cases according to the value of $b$. For nonzero squares $b$,
we use the frequencies in Lemma~\ref{lem:second-even-counts}.

\emph{Case (i).} Let $b=0$. The pair $(0,0)$ gives the zero word.
For each $a\ne0$, the first case of Lemma~\ref{lem:second-trace-count}
gives $\operatorname{wt}(\mathbf c_2(a,0))=(p-1)p^{2e-2}$.
There are $q-1$ such $a$, giving the first two terms
$1+(q-1)z^{(p-1)p^{2e-2}}$ of~\eqref{eq:second-even-we}.

\emph{Case (ii).} Let $b$ be a nonsquare. By~\eqref{eq:second-Sb-size},
$S_b=\varnothing$, so $h_2(a,b)=0$ by~\eqref{eq:second-h2}.
Substituting $|S_b|=h_2(a,b)=0$ into~\eqref{eq:second-weight-before-parity} gives
\[
\operatorname{wt}(\mathbf c_2(a,b))
=(p-1)(p^{2e-2}+p^{e-1}-p^{e-2}).
\]
There are $(q-1)/2$ nonsquares $b\in\mathbb F_q^*$, and for each
$b$ all $q$ choices of $a$ give this weight. Its coefficient
in~\eqref{eq:second-even-we} is $q(q-1)/2$.

\emph{Case (iii).} Let $b$ be a nonzero square. Substituting
$|S_b|=2(p-1)$ from~\eqref{eq:second-Sb-size}
into~\eqref{eq:second-weight-before-parity} gives
\[
\begin{aligned}
\operatorname{wt}(\mathbf c_2(a,b))
=(p-1)p^{2e-2}+(p-1-h_2(a,b))p^{e-1}+(p-1)p^{e-2}=A-h_2(a,b)p^{e-1}.
\end{aligned}
\]
where $A$ is given in (\ref{eq:dds33}).
Lemma~\ref{lem:second-even-counts} counts exactly the pairs $(a,b)$
under consideration. Thus the frequency on the row indexed by $h_2(a,b)$
in~\eqref{eq:even-h-polynomial} is the contribution of that row
to the coefficient of $z^{A-hp^{e-1}}$, where $A$ is given in (\ref{eq:dds33}).
Taking $h_2(a,b)=0,2,4,p-1,p+1,2(p-1)$ in the order
of~\eqref{eq:even-h-polynomial} gives the last six terms
of~\eqref{eq:second-even-we}, with equal powers of $z$ collected.
\end{proof}

\begin{example}
Let $p=3$ and $e=2$. By Theorem~\ref{thm:second-even}, $\mathcal{C}_{D_2}$ is a
five weight $[32,4,14]_3$ linear code. Substituting these values into
\eqref{eq:second-even-we} and collecting the terms of weights $14$ and $20$
gives
\[
W_{\mathcal{C}_{D_2}}(z)=1+4z^{14}+8z^{18}+16z^{20}+36z^{22}+16z^{26}.
\]
\end{example}

For odd $e$, we use~\eqref{eq:1} to determine the generalized Hamming
weights of $\mathcal{C}_{D_2}$ from the maximum of $|D_2\cap W|$.
We first bound $|D_2\cap W|$ for an arbitrary subspace $W$.

\begin{lemma}\label{lem:second-subspace-bound}
Let $e$ be odd. For every $\mathbb F_p$-subspace $W\leq V$, we have
\[
|D_2\cap W|\leq \frac{|W|}{p}+(p-1)p^{e-1}-1.
\]
\end{lemma}

\begin{proof}
Let $X$ be the image of $W$ under $(x,z)\mapsto x$ and let
$Y=\{y:(0,y)\in W\}$. Lemma~\ref{lem:rank-nullity} gives
$|X||Y|=|W|$. For each $x\in X$, choose $(x,y_x)\in W$.
The points of $W$ over $x$ are precisely $(x,y_x+y)$, $y\in Y$.
Their trace condition is
\[
\Tr(x^2y)=-\Tr(x+x^2y_x).
\]
Put $Y^\perp=\{u:\Tr(uy)=0\text{ for every }y\in Y\}$ and
$K=\{x\in X:x^2\in Y^\perp\}$. For $x\in X\setminus K$,
$y\mapsto\Tr(x^2y)$ maps $Y$ onto $\mathbb F_p$. By
Lemma~\ref{lem:rank-nullity}, each value has $|Y|/p$ preimages.
For $x\in K$, the equation has $|Y|$ solutions in $Y$ if
$\Tr(x+x^2y_x)=0$ and no solution in $Y$ otherwise.
This also covers $Y=\{0\}$, for which $K=X$.
By Lemma~\ref{lem:6} and nondegeneracy of the trace pairing,
\[
|K|\le\#\{x\in\mathbb F_q:x^2\in Y^\perp\}
      =|Y^\perp|=q/|Y|.
\]
Including the origin in the count, we obtain
\[
\begin{aligned}
|D_2\cap W|+1
 \le (|X|-|K|)|Y|/p+|K||Y|=|W|/p+(p-1)|K||Y|/p
 \le |W|/p+(p-1)p^{e-1}.
\end{aligned}
\]
\end{proof}

\begin{lemma}\label{lem:second-max-intersection}
Let $e$ be odd. For $1\leq r\leq 2e$, we have
\[
\max_{\substack{W\leq V\\ \dim W=2e-r}} |D_2\cap W|
=
\begin{cases}
p^{2e-r-1}+(p-1)p^{e-1}-1, & 1\leq r\leq e,\\
p^{2e-r}-1, & e<r\leq 2e.
\end{cases}
\]
\end{lemma}

\begin{proof}
First let $1\le r\le e$. Every $W$ of dimension $2e-r$ has
$|W|=p^{2e-r}$, so Lemma~\ref{lem:second-subspace-bound} gives
\[
|D_2\cap W|\leq p^{2e-r-1}+(p-1)p^{e-1}-1.
\]
To attain the upper bound, choose an $(e-r)$-dimensional
$\mathbb F_p$-subspace $X_0$ of $\mathbb F_q$ and set
$W=X_0\times\mathbb F_q$. Then $\dim_{\mathbb F_p}W=(e-r)+e=2e-r$.
For each fixed $x\in X_0$, the second coordinate $y$ ranges over
$\mathbb F_q$. If $x=0$, the equation $\Tr(x+x^2y)=0$ holds for every
$y\in\mathbb F_q$. Excluding $(0,0)$ leaves the $q-1$ points
$(0,y)$ with $y\in\mathbb F_q^*$.

If $x\in X_0\setminus\{0\}$, the defining equation becomes
$\Tr(x^2y)=-\Tr(x)$. Since $x^2\ne0$, taking $d=x^2$ and $s=-\Tr(x)$
in~\eqref{eq:single-trace-count} gives
\[
\#\{y\in\mathbb F_q:\Tr(x^2y)=-\Tr(x)\}=p^{e-1}.
\]
There are $p^{e-r}-1$ nonzero choices of $x$ in $X_0$.
Summing over the first coordinates and using $q=p^e$, we obtain
\[
\begin{aligned}
|D_2\cap W|=(q-1)+(p^{e-r}-1)p^{e-1}=p^{2e-r-1}+(p-1)p^{e-1}-1,
\end{aligned}
\]
which attains the asserted maximum.

Now let $e<r\le2e$. Since $(0,0)\notin D_2$,
$|D_2\cap W|\le p^{2e-r}-1$. Choose $Y_0\le\mathbb F_q$ of
dimension $2e-r$ and take $W=\{0\}\times Y_0$. Every nonzero point
of $W$ lies in $D_2$, so equality holds.
\end{proof}

\begin{theorem}\label{thm:6}
Let $e$ be an odd, the weight hierarchy of $\mathcal{C}_{D_2}$ is
\begin{equation}\label{eq:25}
d_r(\mathcal{C}_{D_2})=
\begin{cases}
p^{2e-1}-p^{2e-r-1},&1\leq r\leq e,\\
n+1-p^{2e-r},&e<r\leq2e.
\end{cases}
\end{equation}
\end{theorem}

\begin{proof}
Theorem~\ref{thm:5} gives
$\dim \mathcal{C}_{D_2}=2e$ and $n=(q-1)(p^{e-1}+1)$.
By~\eqref{eq:1}, we subtract the maximum in
Lemma~\ref{lem:second-max-intersection} from $n$.
For $1\le r\le e$, this gives
\[
n-\bigl(p^{2e-r-1}+(p-1)p^{e-1}-1\bigr)
=p^{2e-1}-p^{2e-r-1}.
\]
For $e<r\le2e$, it gives $n-(p^{2e-r}-1)=n+1-p^{2e-r}$.
\end{proof}

\begin{example}\label{ex:2}
Let $p=5$ and $e=3$. By Theorem~\ref{thm:5}, $\mathcal{C}_{D_2}$ is a
three weight $[3224,6,2500]_5$ linear code. Substituting $p=5$ and
$e=3$ into~\eqref{eq:22} gives
\[
W_{C_{D_2}}(z)=1+724z^{2500}+5000z^{2550}+9900z^{2600}.
\]
Equation~\eqref{eq:25} gives
\[
d_1=2500,\quad d_2=3000,\quad d_3=3100,\quad
d_4=3200,\quad d_5=3220,\quad d_6=3224.
\]
\end{example}

\begin{example}\label{ex:second-ternary-odd}
Let $p=3$ and $e=3$. By Theorem~\ref{thm:5}, $\mathcal{C}_{D_2}$ is a
two-weight $[260,6,162]_3$ linear code. Combining the two terms
of weight $162$ in~\eqref{eq:22} gives
\[
W_{\mathcal{C}_{D_2}}(z)=1+260z^{162}+468z^{180}.
\]
Equation~\eqref{eq:25} gives
\[
d_1=162,\quad d_2=216,\quad d_3=234,\quad
d_4=252,\quad d_5=258,\quad d_6=260.
\]
\end{example}

\begin{theorem}\label{thm:second-minimal}
For every odd prime $p$, the code $\mathcal{C}_{D_2}$ is minimal if and only
if $e\ge2$.
\end{theorem}

\begin{proof}
For odd $e\ge3$, \eqref{eq:22} gives the smallest and largest nonzero
weights, and their ratio is
\[
\frac{w_{\min}}{w_{\max}}=\frac{p^{e-1}}{p^{e-1}+1}
>\frac{p-1}{p},
\]
since $p^{e-1}>p-1$. For even $e\ge4$, the largest and smallest
positive exponents in~\eqref{eq:second-even-we} are $A$ and
$A-2(p-1)p^{e-1}$, respectively, and both have positive coefficients.
Substituting $A$ from~\eqref{eq:dds33} gives
\[
\frac{w_{\min}}{w_{\max}}=\frac{p^e-p+1}{p^e+p+1}>\frac{p-1}{p}.
\]
The last inequality is equivalent to $p^e>2p^2-p-1$.
The Ashikhmin Barg criterion~\cite{AshikhminBarg1998} gives
minimality for all $e\ge3$.

Let $e=2$. Theorem~\ref{thm:second-even} gives $\dim \mathcal{C}_{D_2}=4$,
so $D_2$ spans $V$. Fix $(a,b)\ne(0,0)$ and let
\[
H=\{(x,y):\Tr(ax+by)=0\},\qquad
E=\operatorname{span}_{\mathbb F_p}(D_2\cap H),\qquad \pi(x,y)=x.
\]
By Lemma~\ref{lem:minimal-hyperplane}, it suffices to show $\dim E=3$.
If $b=0$, all nonzero vertical points lie in $D_2\cap H$, so
$\ker(\pi|_E)=\{0\}\times\mathbb F_q$. For every nonzero $x$ with
$\Tr(ax)=0$, \eqref{eq:single-trace-count} gives a $y$ with
$\Tr(x^2y)=-\Tr(x)$. Thus $\pi(E)=\{x:\Tr(ax)=0\}$ has dimension
one. Applying Lemma~\ref{lem:rank-nullity} to $\pi|_E$ gives
\[
\dim E = \dim\ker(\pi|_E) + \dim\pi(E) = 2 + 1 = 3.
\]

If $b\ne0$, the vertical points of $H$ satisfy $\Tr(by)=0$,
and all its nonzero vertical points lie in $D_2$. Thus
$\ker(\pi|_E)=\{0\}\times\{y:\Tr(by)=0\}$ has dimension one.
For every $x\in\mathbb F_q^*\setminus S_b$, the two trace equations
in~\eqref{eq:second-trace-system} have $p^{e-2}=1$ common solution,
as shown in Lemma~\ref{lem:second-trace-count}. Each such $x$
belongs to $\pi(E)$. By~\eqref{eq:second-Sb-size}, $\pi(E)$ contains
at least $p^2-1-2(p-1)=(p-1)^2>p-1$ nonzero elements. Every
one-dimensional subspace has only $p-1$ nonzero elements, so
$\pi(E)=\mathbb F_q$. Applying Lemma~\ref{lem:rank-nullity} to $\pi|_E$ gives
\[
\dim E = \dim\ker(\pi|_E) + \dim\pi(E) = 2 + 1 = 3.
\]

Finally, suppose that $e=1$. Then $\mathbb F_q=\mathbb F_p$ and
$\Tr(u)=u$ for every $u\in\mathbb F_p$. Hence the equation defining
$D_2$ becomes
\[
x+x^2y=x(1+xy)=0.
\]
If $x=0$, every $y\in\mathbb F_p^*$ gives a point of $D_2$,
since the origin is excluded. If $x\ne0$, the equation gives
$y=-x^{-1}$. Thus,
\[
D_2=\{(0,y):y\in\mathbb F_p^*\}
    \cup\{(x,-x^{-1}):x\in\mathbb F_p^*\}.
\]

By the definition of $\mathcal{C}_{D_2}$, taking $(a,b)=(1,0)$ and $(0,1)$, we obtain
\[
\begin{aligned}
\mathbf c_2(1,0)
 &=\bigl(0,0,\ldots,0
         \mid 1,2,\ldots,p-1\bigr),\\
\mathbf c_2(0,1)
 &=\bigl(1,2,\ldots,p-1
         \mid -1,-2^{-1},\ldots,-(p-1)^{-1}\bigr).
\end{aligned}
\]
Thus $\mathbf c_2(1,0)$ is supported on the last $p-1$
coordinates, whereas $\mathbf c_2(0,1)$ is nonzero in all
$2(p-1)$ coordinates. Hence
\[
\operatorname{Supp}\bigl(\mathbf c_2(1,0)\bigr)
\subsetneq
\operatorname{Supp}\bigl(\mathbf c_2(0,1)\bigr).
\]
Since nonzero scalar multiples have the same support, these two
codewords are not scalar multiples of each other. Therefore
$\mathcal{C}_{D_2}$ is not minimal.
\end{proof}

\begin{remark}\label{rem:minimal-outside-ab}
When $e=2$, the term in~\eqref{eq:second-even-we} containing the
factor $p^{e-2}-1$ has coefficient zero. Thus, we have
$w_{\min}=p^3-p^2-p-1$ and $w_{\max}=p^3-1$. Hence
\[
\frac{w_{\min}}{w_{\max}}-\frac{p-1}{p}
=-\frac{p^2+1}{p(p^3-1)}<0.
\]
By Theorem~\ref{thm:second-minimal}, $\mathcal{C}_{D_2}$ is a minimal code
violating the Ashikhmin Barg condition for every odd prime $p$.
\end{remark}

\section{Concluding Remarks}\label{sec:conclusion}

We constructed two families of few weight $p$-ary linear codes
without requiring the defining functions to be quadratic forms.
For each $x\ne0$, the set $\{y\in\mathbb F_q:(x,y)\in D_i\}$
is an affine hyperplane over $\mathbb F_p$. We used this property
both to count zero coordinates and to bound the size of
$D_i\cap W$ for subspaces $W$ of a given dimension.
All results for $\mathcal{C}_{D_1}$ assume~\eqref{eq:fifth-hypothesis}.

\begin{enumerate}
\item The weight distributions show that $\mathcal{C}_{D_1}$ has two or three
nonzero weights. For $\mathcal{C}_{D_2}$, the number of nonzero weights is two
or three for odd $e$ and ranges from five to eight for even $e$.
All two weight cases yield the known distribution in
Remark~\ref{rem:first-two-weights}. To the best of our knowledge,
the remaining weight distributions are new.

\item We obtained explicit formulas for all generalized Hamming
weights of $\mathcal{C}_{D_1}$ and, for odd $e$, of $\mathcal{C}_{D_2}$. For each
$1\leq r\leq 2e$, we constructed a subspace $W$ of dimension
$2e-r$ that maximizes $|D_i\cap W|$.

\item In both families, the code is minimal if and only if $e\geq2$.
Heng, Ding, and Zhou~\cite[Sec.~5]{HengDingZhou2018} suggested
constructing further infinite families of nonbinary minimal codes
that violate the Ashikhmin Barg condition. Taking $e=2$ in our
second construction gives such a family, with a four dimensional
minimal code for every odd prime $p$.
\end{enumerate}

\end{document}